\PassOptionsToPackage{dvipsnames}{xcolor}
\PassOptionsToPackage{nameinlink}{cleveref}
\documentclass[a4paper,UKenglish,cleveref,autoref,nosubfigcap,nolineno]{socg-lipics-v2021}

\usepackage[subrefformat=simple,labelformat=simple,position=b,justification=centering]{subcaption}
\usepackage{alphalph}
\renewcommand{\thesubfigure}{(\alphalph{\value{subfigure}})}
\usepackage{nicefrac}
\usepackage{mathtools}
\usepackage{xspace}
\usepackage{complexity}
\usepackage{xcolor}
\usepackage{thmtools}

\DeclareFontShape{T1}{lmr}{m}{scit}{<->ssub*lmr/m/scsl}{}

\makeatletter
\@ifundefined{newcounteralias}{}{%
  \renewcommand\thmt@autorefsetup{%
    \@xa\def\csname\thmt@envname autorefname\@xa\endcsname\@xa{\thmt@thmname}%
  }%
}
\makeatother

\theoremstyle{definition}

\crefname{problem}{Problem}{Problems}

\crefname{observation}{Observation}{Observations}

\graphicspath{{./figures/}}

\definecolor{signalblue1}{RGB}{58,118,240}
\newcommand{\defn}[1]{\emph{\textcolor{signalblue1}{#1}}}
\newcommand{\tw}{\operatorname{tw}}

\title{Treewidth~Explodes~in~Upward~Planar~Triangulations}

\author{Christian Rieck}{Institute of Mathematics, University of Kassel, Germany}{christian.rieck@mathematik.uni-kassel.de}{https://orcid.org/0000-0003-0846-5163}{}
\author{Samuel Schneider}{Department of Computer Science, Karlsruhe Institute of Technology, Germany}{samuel.schneider@kit.edu}{https://orcid.org/0009-0002-9680-4048}{}
\author{Michał T.\ Seweryn}{Theoretical Computer Science Department, Jagiellonian University, Poland}{mtseweryn@proton.me}{https://orcid.org/0000-0001-9871-7509}{}

\authorrunning{C.\,Rieck, S.\,Schneider, M.\,T.\,Seweryn}

\Copyright{Christian Rieck, Samuel Schneider, Michał T.~Seweryn}



\funding{}

\acknowledgements{Research on this topic started at the Order and Geometry Workshop 2026 in Trebnitz, Germany.
We thank the organizers and all participants for fun discussions and the enjoyable week.}

\hideLIPIcs

\begin{document}

    \maketitle

    \begin{abstract}
        Biedl and Ruiz Velázquez~[Comput. Geom. 2013] showed that every undirected planar graph of treewidth at most $k \ge 3$ admits a triangulation of treewidth at most $k$. 
        
        In this paper, we show that requiring upward planarity changes the answer dramatically. 
        An~upward planar drawing is a crossing-free drawing of a digraph in which every edge is directed monotonically upward.
        Even when the input has treewidth two, every upward planar triangulation may have arbitrarily large treewidth: for every $k\geq 2$, we construct an upward planar partial $2$-tree whose every upward planar triangulation has treewidth at least~$k$.
        Yet every upward planar $2$-tree admits an upward planar triangulation of treewidth at most six on the same vertex set. 
        Thus, a constant bound holds for upward planar $2$-trees but fails for upward planar partial $2$-trees. 
        
        Finally, we consider the computational complexity of deciding whether an upward planar graph admits an upward planar triangulation of treewidth at most $k$.
        We show that this problem is \NP-complete.         
        Furthermore, we show that every upward planar graph of treewidth $k\ge 2$ with a unique source and a unique sink admits an upward planar triangulation of treewidth at most $k+1$. 
        Moreover, we show that even on this class, deciding whether treewidth $k$ suffices is polynomial-time equivalent to computing the treewidth of a planar graph.
        It is a long-standing open question whether the latter problem admits a polynomial-time algorithm.
    \end{abstract}

\section{Introduction}\label{sec:introduction}

Constructing planar drawings with prescribed geometric properties has a long history. 
Tutte~\cite{tutte1963draw} showed how to obtain straight-line drawings of $3$-connected planar graphs with convex faces by solving a system of linear equations.
Other graph drawing algorithms first augment the input to a triangulation; the grid-drawing algorithm of de Fraysseix, Pach, and Pollack is a prominent example~\cite{DBLP:journals/combinatorica/FraysseixPP90}. 
Triangulations provide access to tools such as canonical orderings~\cite{DBLP:journals/combinatorica/FraysseixPP90} and Schnyder woods~\cite{schnyder-woords,DBLP:conf/soda/Schnyder90}, which may be used to construct nice drawings. 
Deleting the added edges then yields a drawing of the original graph. 
However, the augmentation may change structural properties that are important for subsequent arguments or algorithms. 
This motivates the search for triangulations that preserve these properties, or at least control how much they change.

Treewidth is one such property: it measures how a graph can be decomposed into small pieces arranged in a tree structure and plays a central role in structural graph theory and the design and development of algorithms. 
In fact, many \NP-hard problems admit efficient algorithms on graphs of bounded treewidth by using dynamic programming~\cite{DBLP:journals/dam/ArnborgP89,DBLP:journals/iandc/BodlaenderCKN15,DBLP:journals/cj/BodlaenderK08,DBLP:journals/talg/CyganNPPRW22}. 
However, an augmentation that increases the treewidth of the original graph without control may make those techniques ineffective. 
It is therefore natural to ask whether the treewidth of an augmented graph can be bounded in terms of the treewidth of the input, independently of its number of vertices.

Biedl and Ruiz Velázquez~\cite{DBLP:journals/comgeo/BiedlV13} proved that every undirected planar graph with at least~$4$ vertices and treewidth $k$ can be augmented to a triangulation on the same vertex set whose treewidth is at most $\max\{3,k\}$.
In other words, every planar graph (except for the unavoidable lower bound of $3$) can be triangulated without increasing its treewidth.
In~subsequent work, Biedl~\cite{DBLP:conf/wg/Biedl15} showed that also the pathwidth of a resulting triangulation can be bounded in terms of the pathwidth of the input graph.

\begin{figure}
    \centering
    \begin{subfigure}{0.495\textwidth}%
        \centering%
        \includegraphics[page=1]{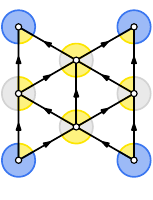}%
        \subcaption{}%
        \label{fig:width4_2tree}
    \end{subfigure}%
    \begin{subfigure}{0.495\textwidth}
        \centering
        \includegraphics[page=2]{figures/intro.pdf}
        \subcaption{}
        \label{fig:k4}
    \end{subfigure}
    \caption{\subref{fig:width4_2tree} An upward planar drawing of the $2$-tree for which every upward planar triangulation has treewidth at least~$4$~\cite{DBLP:journals/theoretics/JungeblutMU25}.
    Small (yellow), flat (gray), and large (blue) angles are highlighted.
    \subref{fig:k4} A planar directed acyclic graph that is not upward planar.}
    \label{fig:placeholder}
\end{figure}

For directed graphs, the directions of the edges impose additional requirements.
An \emph{upward planar drawing} is a crossing-free drawing in which every edge is represented by a curve that is strictly increasing in the vertical direction from its tail to its head. 
Upward planar graphs arise for example in the visualization of phylogenetic networks~\cite{DBLP:journals/jgaa/KlawitterM22}. 
They may also serve as intermediate configurations in algorithms for drawing directed graphs with few crossings~\cite{DBLP:journals/jgaa/ChimaniGMW11}.
Due to geometric constraints, augmenting an upward planar graph to a triangulation requires more than finding a planar triangulation of its underlying undirected graph: in particular, the added edges must admit orientations such that the resulting directed graph remains upward planar and preserves the directions of all original edges.
Indeed, Jungeblut, Merker, and Ueckerdt~\cite{DBLP:journals/theoretics/JungeblutMU25} give an upward planar $2$-tree such that every upward planar triangulation that contains this graph as a subgraph has treewidth at least~$4$ (\cref{fig:width4_2tree}).
To the best of our knowledge, there was no graph known prior to our work such that the treewidth of every upward planar triangulation that contains this graph increases by more than two.

\subparagraph{Our contribution.}\label{subsec:contribution}

In this paper, we investigate whether an upward planar graph can be triangulated while controlling its treewidth. 
Throughout, the treewidth of a digraph refers to that of its underlying undirected graph. 
An upward planar triangulation of a digraph is obtained by adding directed edges while preserving upward planarity. 

We first show that, in general, even allowing the resulting treewidth to depend arbitrarily on the input treewidth is insufficient. 
Already for upward planar partial $2$-trees, every upward planar triangulation can be forced to have large treewidth.

\begin{restatable}{theorem}{partialTwoTreeCounterexample}\label{thm:Dk}
    For every integer $k \ge 2$, there exists an upward planar partial $2$-tree $D_k$ such that 
    every upward planar triangulation that contains $D_k$ as a subgraph has treewidth~at~least~$k$.
\end{restatable}

Even stronger, every upward planar triangulation that contains $D_k$ as a subgraph contains a subdivision of a $k \times k$ grid as a subgraph.
Since proving this increases the technicality of the proof quite a bit, we refer for the proof of this to \cref{app:counterexample}.

We contrast this by showing that unlike upward planar partial $2$-trees, upward planar $2$-trees can be triangulated with a constant treewidth.

\begin{restatable}{theorem}{twoTrees}\label{thm:2-trees}
    Let $G$ be an upward planar $2$-tree.
    Then, $G$ is a spanning subgraph of an upward planar triangulation of treewidth at most~$6$.
\end{restatable}

The same holds for graphs with an upward and outerplanar embedding.

\begin{restatable}{theorem}{outerplanar}\label{thm:outerplanar}
    Let $G$ be a directed graph on at least three vertices that admits an embedding that is both upward and outerplanar.
    Then, $G$ is a spanning subgraph of an upward planar triangulation of treewidth at most~$6$.
\end{restatable}

Next, we consider the computational complexity of \textsc{Upward Planar Triangulation}, which asks whether a given upward planar graph with treewidth $k$ admits a triangulation of the same treewidth.
We connect this to the computational complexity of \textsc{Planar~Treewidth} which asks whether a given planar graph has treewidth at most a specified integer.
It is a long-standing open problem, whether \textsc{Planar Treewidth} is \NP-hard.

\begin{restatable}[$\star$]{theorem}{thmComplexityEquivalence}\label{thm:complexityEquivalence}
	The restriction of \textsc{Upward Planar Triangulation} to graphs with a unique source and a unique sink is equivalent to \textsc{Planar Treewidth} under polynomial-time Turing reductions.
	This holds whether or not the digraph's treewidth is given.
\end{restatable}

Thus, even on this restricted class, deciding whether \textsc{Upward Planar Triangulation} can preserve treewidth is polynomial-time solvable if and only if \textsc{Planar Treewidth} is polynomial-time solvable.
Finally, we show that for general upward planar graphs this problem becomes \NP-complete.

\begin{restatable}[$\star$]{theorem}{thmNPCompleteness}\label{thm:np-completeness}
    Given an upward planar digraph $G$ and an integer $k$, deciding whether~$G$ has an upward planar triangulation of treewidth at most $k$ is \NP-complete. 
    The problem remains \NP-complete when $G$ is promised to have treewidth exactly~$k$.
\end{restatable}

Due to space constraints, statements marked with ($\star$) are proven in the~appendix.

\subparagraph{Related work.}\label{subsec:relwork}
Treewidth was independently discovered and introduced by Bertelè and Brioschi~\cite{bertele1973non}, Halin~\cite{halin1976s}, as well as Robertson and Seymour~\cite{DBLP:journals/jct/RobertsonS84}.
Arnborg, Corneil, and Proskurowski~\cite{arnborg1987complexity} show that given a graph $G$ and an integer $k$, deciding whether $G$ has treewidth at most $k$ is \NP-complete.
The same question for planar graphs remains wide open~\cite{DBLP:conf/iwpec/GrigorievKTZ25,DBLP:journals/algorithmica/JohnsonMOPPSL25}.
Treewidth also plays a central role in the structural theory of planar graphs:
Dujmović, Joret, Micek, Morin, Ueckerdt, and Wood~\cite{DBLP:journals/jacm/DujmovicJMMUW20} show that every planar graph is a subgraph of the strong product of a path and a graph of treewidth at most eight. 
Ueckerdt, Wood, and Yi~\cite{DBLP:journals/combinatorics/UeckerdtWY22} subsequently improved this bound to six.

Several augmentation results preserve the properties of planar graphs. 
Kratochvíl and Vaner~\cite{kratochvil2012noteplanarpartial3trees} show that every planar partial 3-tree can be completed to a planar 3-tree while preserving a prescribed plane embedding.
Biedl~\cite{DBLP:journals/dam/Biedl15} shows that every $k$-outerplanar graph admits a $(k+1)$-outerplanar triangulation, while Biedl, Kant, and Kaufmann~\cite{DBLP:journals/algorithmica/BiedlKK97} investigate the problem of triangulating planar graphs under a four-connectivity requirement.
More broadly, geometric augmentation problems ask whether edges can be added to achieve prescribed properties while maintaining a crossing-free drawing; Hurtado and Tóth~\cite{Hurtado2013} survey this area.
Such problems can be difficult even for simple inputs: Pilz, Rollin, Schlipf, and Schulz~\cite{DBLP:conf/gd/PilzRS020} prove \NP-hardness of augmenting a simple polygon with a compatible, edge-disjoint straight-line perfect matching.
Akitaya, Dallant, Demaine, Kaufmann, Kleist, Stock, Tóth, and Ueckerdt~\cite{DBLP:conf/gd/AkitayaDD0KSTU25} establish hardness results for minimum connectivity augmentation in abstract, embedded, and geometric settings. 
Allowing additional vertices, Goetze, Jungeblut, and Ueckerdt~\cite{DBLP:journals/algorithmica/GoetzeJU26} give polynomial-time algorithms for completion to connected and \mbox{$2$-connected} planar cubic graphs, whereas completion to a $3$-connected planar cubic graph is \NP-hard when the embedding is freely chosen.

Garg and Tamassia~\cite{DBLP:journals/siamcomp/GargT01} show that upward planarity testing is \NP-complete.
However, Bertolazzi, Di Battista, Mannino, and Tamassia~\cite{DBLP:journals/siamcomp/BertolazziBMT98} obtain a linear-time algorithm for single-source digraphs.
Di Battista and Tamassia~\cite{DBLP:journals/tcs/BattistaT88} characterize upward planar graphs through containment in planar $st$-graphs and provide algorithms for upward representations, including straight-line drawings.
The relationship between upward planarity and treewidth has also been studied algorithmically: 
Chaplick, Di Giacomo, Frati, Ganian, Raftopoulou, and Simonov~\cite{DBLP:conf/compgeom/ChaplickGFGRS22} give an \XP\ algorithm parameterized by treewidth and \FPT\ algorithms parameterized by the number of sources or by treedepth.
The problem was also shown to be~\W[1]-hard with respect to treewidth by Jansen, Khazaliya, Kindermann, Liotta, Montecchiani, and Simonov~\cite{DBLP:journals/siamdm/JansenKKLMS26}.
For directed partial $2$-trees, whose underlying undirected graphs have treewidth at most two, Didimo, Giordano, and Liotta~\cite{DBLP:journals/siamdm/DidimoGL09} obtain an $\mathcal{O}(n^4)$-time testing algorithm that was subsequently improved to $\mathcal{O}(n^2)$~\cite{DBLP:conf/gd/ChaplickGFGRS22}.

A somewhat surprising fact may be that even for outerplanar DAGs, upward planarity is not guaranteed: Papakostas~\cite{DBLP:journals/dmtcs/AngeliniBCCLHLPPR25,DBLP:conf/gd/Papakostas94} gives an example on only eight vertices that admits no upward planar drawing. 
Nevertheless, he shows that upward planarity can be tested in polynomial time for outerplanar DAGs.
Furthermore, Frati~\cite{DBLP:journals/tcs/Frati24} shows that upward planarity testing of biconnected outerplanar DAGs solves \textsc{Partition} with unary weights.

\section{Preliminaries}\label{sec:preliminaries}

We write $[k]$ as a shorthand for $\{1, \ldots, k\}$.
We study simple undirected graphs and digraphs.
In a directed edge $e = (u, v)$, $u$ is the \defn{tail} of $e$, and $v$ is the \defn{head} of $e$.
We also say that $e$ is \defn{outgoing} from $u$ and \defn{incoming} to $v$.
In a digraph, a \defn{source} is a vertex with no incoming edges, and a \defn{sink} is a vertex with no outgoing edges.
The \defn{underlying graph} of a digraph $G$ is the undirected graph on the same vertex set as $G$ in which two vertices $x, y$ are adjacent if~$G$ contains $(x, y)$ or $(y, x)$ as an edge.

\subparagraph{Upward planarity.}

An \defn{upward planar drawing} of a digraph $G$ is a planar drawing $\Gamma$ of its underlying graph such that for each edge $(u, v) \in E(G)$, $\Gamma(uv)$ is a curve from $\Gamma(u)$ to $\Gamma(v)$ that is strictly increasing in the $y$-coordinate.
An \defn{upward planar graph} is a digraph that admits an upward planar drawing.
Note that an upward planar graph is an acyclic digraph, i.e., a DAG.
An upward planar graph is \defn{triangulated} if it admits a triangulated upward planar drawing.
A~\defn{triangulation} of an upward planar graph~$G$ is a triangulated upward planar graph containing~$G$ as a spanning subgraph.

An~\defn{angle} in a planar embedding is a triple of distinct vertices $(v_1, u, v_2)$ where $v_1$ and $v_2$ are two neighbors of $u$ in $G$ such that the edge $uv_2$ is immediately followed by the edge $uv_1$ in the rotation at $u$.
If $f$ is the face containing the wedge swept counter-clockwise from $\Gamma(uv_2)$ to $\Gamma(uv_1)$, then we call $(v_1, u, v_2)$ the angle \defn{of} $f$ at $u$.
Given a digraph $G$ with a fixed planar embedding of the underlying graph, we call an angle $(v_1, u, v_2)$~\defn{flat} if one of the two edges between $u$ and $\{v_1, v_2\}$ is incoming to $u$ and the other is outgoing from $u$.

Let $G$ be a digraph with a planar embedding of its underlying graph.
We say that the planar embedding is \defn{bimodal} if for each vertex $u$, the edges outgoing from $u$ appear consecutively in the cyclic ordering of edges incident to $u$.
If an embedding is upward planar it is also bimodal.
We argue that if the planar embedding arises from an upward planar drawing $\Gamma$, then it is bimodal.
List the edges incident to a vertex $u$ in the order in which their curves first cross a small circle centered at $\Gamma(u)$, going counter-clockwise from the leftmost point of the circle: $(e_1, \ldots, e_k)$.
If $u$ has $a$ incoming and $b$ outgoing edges, then the edges $e_i$ with $i\le a$ are incoming, and the edges $e_i$ with $i \ge a + 1$ are outgoing.
For $1 \le i < j \le a$ we say that $e_i$ is \defn{left of} $e_j$, and for $a + 1 \le i < j \le a + b$ we say that $e_j$ is \defn{left of} $e_i$.
If $e'$ is left of $e''$, we also say that $e''$ is \defn{right of} $e'$.
In an upward planar drawing $\Gamma$ of $G$, there are two types of non-flat angles: small and large.
Let $(v_1,u,v_2)$ be a non-flat angle. 
If both edges leave $u$, we call the angle \defn{small} or \defn{large} according to whether $uv_1$ lies to the left or to the right of $uv_2$, respectively. 
If both edges enter $u$, the roles of left and right are reversed.
See \cref{fig:width4_2tree} for an example.
Note that if $(v_1, u, v_2)$ is small, then the two edges of $G$ between~$u$ and $v_1, v_2$ are consecutive edges outgoing from $u$ or consecutive edges incoming to $u$, and if $(v_1, u, v_2)$ is large, then $u$ is a source or a sink in $G$.

Two upward planar drawings of a digraph are \defn{equivalent} if they are equivalent as planar drawings and they have the same small angles and thus the same large angles.
An \defn{upward planar embedding} of a digraph $G$ is an equivalence class of upward planar drawings of $G$.

Bertolazzi, Di Battista, Liotta, and Mannino~\cite{DBLP:journals/algorithmica/BertolazziBLM94} gave a characterization of upward planar embeddings.
We use it in the formulation of Chaplick, Di Giacomo, Frati, Ganian, Raftopoulou, and Simonov~\cite[Theorem~1]{DBLP:conf/compgeom/ChaplickGFGRS22}, restricted to digraphs with a 2-connected underlying graph.
Given a planar embedding $\Gamma$, an \defn{angle labeling} for $\Gamma$ is a function assigning each angle in $\Gamma$ a label from the set $\{\textsf{small}, \textsf{flat}, \textsf{large}\}$.
We denote by $S_{\Gamma, A}(f)$ and $L_{\Gamma, A}(f)$ the numbers of angles of a face $f$ labeled $\textsf{small}$ and $\textsf{large}$ by $A$, respectively.

\begin{theorem}[\cite{DBLP:journals/algorithmica/BertolazziBLM94,DBLP:journals/siamdm/DidimoGL09}]\label{thm:angles}
    Let $G$ be a digraph with a $2$-connected underlying graph, and let~$\Gamma$ be a bimodal planar embedding of its underlying graph.
    Let $A$ be an angle labeling for $\Gamma$.
    Then,~$G$ has an upward planar drawing realizing $\Gamma$ in which the labels agree with the types of angles if and only if the following conditions hold:
    \begin{enumerate}[({UP}1)]
        \setcounter{enumi}{-1}
        \item $A$ assigns $\textsf{flat}$ to each flat angle and $\textsf{small}$ or $\textsf{large}$ to each non-flat angle in $\Gamma$.
        \item At every source and every sink of $G$, one angle is labeled $\textsf{large}$ and the remaining angles are labeled $\textsf{small}$.
        \item At every vertex of $G$ which is neither a source nor a sink, two angles are labeled $\textsf{flat}$ and the remaining angles are labeled $\textsf{small}$.
        \item For every face $f$ in $\Gamma$, $S_{\Gamma, A}(f) - L_{\Gamma, A}(f) = 2$ if $f$ is inner and $S_{\Gamma, A}(f) - L_{\Gamma, A}(f) = -2$ if $f$ is outer.
    \end{enumerate}
\end{theorem}
Note that by (UP3), in every upward planar drawing, every inner face bounded by a triangle has two small angles and one flat angle.

\subparagraph{$k$-trees and treewidth.}
For an integer $k \ge 1$, a \defn{$k$-tree} is an undirected graph $G$ on at least $k+1$ vertices whose vertices can be listed as $x_1, \ldots, x_{n}$ so that the vertices $x_1, \ldots, x_{k+1}$ are pairwise adjacent, and for each $i \in \{k+2, \ldots, n\}$, the neighbors of $x_i$ in $\{x_1, \ldots, x_{i-1}\}$ form a clique on exactly $k$ vertices. 
We also call a digraph a \defn{$k$-tree} if its underlying graph is a $k$-tree.
It should always be clear from the context whether we mean an undirected graph or a digraph when we write \emph{$k$-tree}.
A~\defn{partial $k$-tree} is a subgraph of a $k$-tree.
The \defn{treewidth $\tw(G)$} of an undirected graph $G$ is the least integer $k$ such that $G$ is a partial~$k$-tree.
Alternatively, the treewidth of a graph $G$ can be defined using tree decompositions.
A tuple $(T, (B_t)_{t \in V(T)})$ consisting of a tree $T$ and a set of bags $B_t \subseteq V(G)$ is a \defn{tree decomposition} of $G$ if:
\begin{itemize}
    \item $V(G) = \bigcup_{t \in V(T)} B_t$,
    \item for every edge $uv \in E(G)$, there is a vertex $t \in V(T)$ such that $u,v \in B_t$, and
    \item for every vertex $u \in V(G)$, the set $\{t \in V(T) \mid u \in B_t\}$ induces a tree in $T$.
\end{itemize}
The \defn{width} of a tree decomposition $(T, (B_t)_{t \in V(T)})$ is $\max_{t \in V(T)}|B_t| - 1$.
The \defn{treewidth} of~$G$ is the minimum width over all tree decompositions of $G$.
The \defn{treewidth} of a digraph is the treewidth of its underlying graph.
For an integer $k \ge 1$, a \defn{$k \times k$ grid} is a graph on $[k]^2$ in which two vertices $(i_1, j_1)$ and $(i_2, j_2)$ are adjacent if and only if $|i_1-i_2|+|j_1-j_2|=1$.
The~treewidth of the $k \times k$ grid with $k \ge 2$ is exactly $k$~\cite[Corollary~89]{DBLP:journals/tcs/Bodlaender98}.
Since treewidth is a minor-monotone parameter~\cite[Lemma~16]{DBLP:journals/tcs/Bodlaender98}, we have the following.
\begin{observation}\label{obs:grid}
    For every $k \ge 2$, every undirected graph which contains a subgraph isomorphic to a subdivision of the $k \times k$ grid has treewidth at least $k$.
\end{observation}

\section{Spanned triangulations}\label{sec:spanned_triangulations}

We show that an upward planar graph is a subgraph of an upward planar triangulation of treewidth at most~$k$ if and only if it is a \emph{spanning} subgraph of such an upward planar triangulation.
We need this for the proofs of \cref{thm:Dk} in \cref{sec:counterexample} and~\cref{thm:2-trees}~in~\cref{sec:two-trees}.

\begin{restatable}{lemma}{thmUniqueSourceUniqueSink}\label{thm:uniqueSourceUniqueSink}
    Let $G$ be an upward planar graph on at least four vertices with unique source~$s$ and unique sink~$t$.
    The minimum treewidth among all upward planar triangulations containing~$G$ as a subgraph is $\max\{3,\operatorname{tw}(G+st)\}$.
    This is attained by a triangulation containing $G$ as a spanning subgraph.
\end{restatable}

\begin{proof}
    Consider an upward planar triangulation $G'$ that contains $G$ as a subgraph.
    Since in any upward planar triangulation the source and sink are adjacent, there is either the edge~$st \in E(G')$ or $G'$ has a unique source $s'$ and unique sink $t'$ with $\{s,t\} \neq \{s',t'\}$.
    In~the latter case, there is a (possibly trivial) path from $s'$ to $s$ and from $t$ to $t'$ as well as the edge~$s't'$ in $G'$.
    Thus, the underlying undirected graph of $G'$ contains $G + st$ as a minor and consequently has treewidth at least~$\tw(G+st)$.
    
    Let us now argue that~$\max\{3,\tw(G + st)\}$ suffices.
    By Biedl and Ruiz Vel\'azquez~\cite{DBLP:journals/comgeo/BiedlV13}, the underlying undirected graph $H$ of $G + st$ has a triangulation $H'$ on the same vertices as~$H$ of treewidth at most $\max\{3,\tw(G + st)\}$.
    We add the edges in $E(H') \setminus E(H)$ to $G + st$ oriented according to a topological ordering of $G + st$ to obtain a graph $\widetilde{G}$. 
    Then, $\widetilde{G}$ is acyclic and retains its unique source $s$ and sink $t$, as every other vertex retains both an incoming and an outgoing edge.
    By~\cite[Theorem~4]{frati2014}, $\widetilde{G}$ is upward planar.
\end{proof}

Since adding an edge increases the treewidth by at most one, we obtain the following.

\begin{corollary}\label{cor:uptw-plusone}
	Let $G$ be an upward planar graph on at least four vertices with a unique source and a unique sink. 
	If $G$ is a partial $2$-tree, then the minimum treewidth among its triangulations is three. 
	If $G$ has treewidth $k\ge 3$, then this minimum is either $k$ or $k+1$.
\end{corollary}

\begin{lemma}\label{le:no_vertices_needed}
    Let $G$ be an upward planar graph on at least three vertices and $H$ be an upward planar triangulation that contains $G$ as a subgraph.
    Then, there exists a triangulation~$H'$ of~$G$ with $\tw(H') \leq \tw(H)$ and $V(H')=V(G)$.
\end{lemma}

\begin{proof}
    Let $\widetilde{H}$ be an upward planar triangulation with the minimum number of vertices such that $\tw(\widetilde{H}) \leq \tw(H)$ and $G \subseteq \widetilde{H}$.
    If $V(\widetilde{H})=V(G)$, we are done.
    Otherwise, let $v \in V(\widetilde{H}) \setminus V(G)$.
    We may assume $|V(\widetilde{H})| > 4$ as otherwise the subgraph induced by $V(G)$ is a triangulation as well.
    Take a topological ordering $\sigma$ of $\widetilde{H}$ in which $v$ and a neighbor $w$ of $v$ are adjacent.
    Clearly, such a topological ordering exists.
    Contract the edge $vw$ to obtain~$\widetilde{H}'$, let~$z$ be the vertex obtained by contraction, and remove parallel edges.
    The ordering obtained by identifying $v$ and $w$ in $\sigma$ is a topological ordering of~$\widetilde{H}'$.
    Thus, $\widetilde{H}'$ is acyclic.
    Furthermore, note that a vertex is a global source or sink in $\widetilde{H}$ if and only if it is in $\widetilde{H}'$ ($z$ is a global source or sink if and only if $v$ or $w$ is a global source or sink in $\widetilde{H}$).
    In particular, since $\widetilde{H}$ is a triangulation and, thus, has precisely one global source and one global sink, so does $\widetilde{H}'$.
    Moreover, the unique global source and global sink of $\widetilde{H}'$ are adjacent, as they are adjacent in $\widetilde{H}$.
    This gives us that $\widetilde{H}'$ is upward planar~\cite{DBLP:journals/tcs/BattistaT88}.
    By~\cref{thm:uniqueSourceUniqueSink}, there is a triangulation $H'$ of $\widetilde{H}'$ with $\tw(H') \leq \max\{3,\tw(\widetilde{H}')\} \leq \tw(\widetilde{H})$ on the same set of vertices.
    This contradicts the minimality of~$\widetilde{H}$.
\end{proof}

\section{Triangulations of upward planar partial 2-trees}\label{sec:counterexample}

\begin{figure}[th]
    \centering
    \begin{subfigure}{0.495\textwidth}
        \centering
        \includegraphics[page=1]{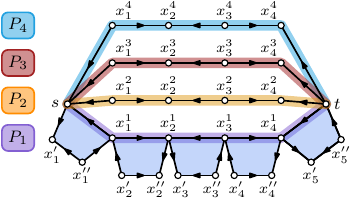}
        \subcaption{}
        \label{fig:Dk-non-upward}
    \end{subfigure}
    \begin{subfigure}{0.495\textwidth}
        \centering
        \includegraphics[page=2]{figures/Dk-with-subdivision.pdf}
        \subcaption{}
        \label{fig:Dk-subdivision}
    \end{subfigure}
    \caption{\subref{fig:Dk-non-upward} A planar (but not upward) drawing of the digraph $D_{k}$ for $k = 4$. Faces bounded by $C_j$ are highlighted blue.
    \subref{fig:Dk-subdivision} The graph that the underlying undirected graph of $D_k$ is a subdivision~of.}
    \label{fig:first}
\end{figure}

We show that triangulating an upward planar graph can force an arbitrary increase in the treewidth of the triangulation, even when the input graph has treewidth two.
The idea is to construct a digraph $D_k$ that already has the rows of a $k\times k$ grid, and that in every upward planar triangulation of this graph we are forced to add edges between consecutive rows.

\begin{figure}
    \centering
    \begin{subfigure}{0.449\textwidth}%
        \centering%
        \includegraphics[page=1]{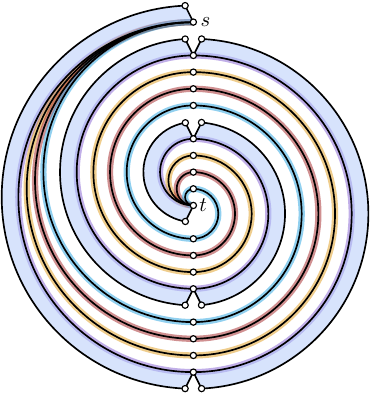}%
        \subcaption{}%
    \end{subfigure}%
    \begin{subfigure}{0.55\textwidth}
        \centering
        \includegraphics[page=2]{figures/Dk-upward-v2.pdf}
        \subcaption{}
    \end{subfigure}
    \caption{Two upward drawings of the digraph $D_{k}$ for $k = 4$ with the faces bounded by $C_j$ shaded blue.
    The paths $P_1,\dots, P_4$ are colored in the same way as in \cref{fig:first}.}
    \label{fig:Dk}
\end{figure}

For every integer $k\geq 2$, the digraph $D_k$ is defined as follows.
There are two distinguished vertices $s$ and $t$.
The underlying undirected graph of $D_k$ is the union of paths $P_1, \ldots, P_k, Q_1, \ldots, Q_{k+1}$ where
\begin{itemize}
    \item $P_1, \ldots, P_k$ are internally disjoint $s$--$t$ paths with $P_i = x_0^i \cdots x_{k+1}^i$ where $x_0^i = s$ and $x_{k+1}^i = t$, and
    \item $Q_1, \ldots, Q_{k+1}$ are internally disjoint paths with $Q_j = x_{j-1}^1 x_j' x_j'' x_j^1$ where $x_j',x_j''$
    do not belong to any path $P_{j'}$.
\end{itemize}
The edges are oriented as follows.
\begin{itemize}
    \item for each $i \in [k]$ and each $j \in [k+1]$, the edge $x_{j-1}^i x_j^i$ is oriented $x_{j-1}^i \leftarrow x_j^i$ if $j$ is odd, and $x_{j-1}^i \rightarrow x_j^i$ if $j$ is even,
    \item for each $j\in[k+1]$, the edges of $Q_j$ are oriented $Q_j = x_{j-1}^1 \rightarrow x_j' \leftarrow x_j'' \rightarrow x_j^1$ if $j$ is odd, and $Q_j = x_{j-1}^1 \leftarrow x_j' \rightarrow x_j'' \leftarrow x_j^1$ if $j$ is even.
\end{itemize}
For each $j \in [k+1]$, let $e_j \coloneqq x_{j-1}^1 x_j^1$ denote the $j$-th edge of $P_1$, and let $C_j \coloneqq Q_j + e_j$.
See~\cref{fig:Dk-non-upward,fig:Dk} for an illustration of $D_k$ for $k=4$.

The digraph $D_k$ has a natural \emph{spiral} upward planar drawing, illustrated in~\cref{fig:Dk} on the left.
In this embedding, the union of the cycles $C_j$ forms a spiral structure, and the paths $P_2, \ldots, P_k$ go in parallel along the spiral.
There exist other upward planar drawings, as shown in~\cref{fig:Dk} on the right, but all upward planar drawings have a similar structure.
In particular%
\footnote{This follows almost immediately from the proof of~\cref{lem:Dk-faces}.},
they all have the same rotation system up to permuting the paths $P_2, \ldots, P_k$ and reversing all cyclic orders.
For a formal proof that $D_k$ is upward planar, refer to \cref{app:counterexample}.

To see that the underlying graph of $D_k$ is a partial $2$-tree, observe that it is a subdivision of the clique sum of a cycle of length~$k+2$ and $2k-1$ triangles (contract $P_2$ to a single edge, $P_3,\dots, P_k$ to $k-2$ paths on $3$ vertices, and the edges $x_1'x_1'', \dots$ $x_{k+1}'x_{k+1}''$).
This graph is depicted in~\cref{fig:Dk-subdivision}.
Since subdividing does not increase the treewidth~\cite[Lemma~2.3]{DBLP:journals/dm/AbrishamiCHS25}, a graph $G$ resulting from the clique sum of two graphs $G_1$ and $G_2$ has treewidth $\max\{\tw(G_1),\tw(G_2)\}$~\cite[Lemma~20]{DBLP:journals/iandc/BodlaenderLTT97}, and a cycle has treewidth~$2$, we get that $D_k$ has treewidth~$2$ as well.
Let us also remark that it is easy to show that $D_k$ has pathwidth~$3$.

\begin{figure}
    \centering
    \includegraphics{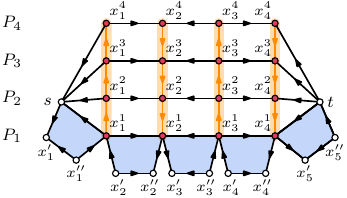}
    \caption{The graph $D_k$ for $k=4$ with the edges $x_j^{i}x_j^{i+1}$ for every $i \in [k-1]$ and $j \in [k]$ added in orange.
    The set $\{x_j^i \mid i,j \in [k]\}$ depicted in red induces a $k \times k$ grid.}
    \label{fig:DK-grid-unsubdivided}
\end{figure}

To show \cref{thm:Dk}, we first show some properties that all upward planar embeddings of~$D_k$ fulfill.
In particular, we show (up to automorphism) that in all upward planar embeddings of $D_k$, every pair of paths $P_i,P_{i+1}$ bounds a face of $D_k$ (cf.\ \cref{lem:Dk-faces}).
Furthermore, we characterize precisely which angles in these faces are assigned which label (cf.\ \cref{lem:Dk-angles}).
To complete the proof of \cref{thm:Dk}, we then show that every triangulation $G$ of $D_k$ contains the edges $x_j^{i}x_j^{i+1}$ for every $i \in [k-1]$ and $j \in [k]$ (see \cref{fig:DK-grid-unsubdivided}), giving us that $G$ contains a subdivision of a $k \times k$ grid.
By \cref{le:no_vertices_needed}, this immediately implies that every upward planar triangulation that contains $D_k$ as a subgraph has treewidth at least~$k$.
Note that even though we show that every triangulation of $D_k$ contains a subdivision of a $k \times k$ grid, this does not immediately give us that every upward planar triangulation that contains $D_k$ as a subgraph contains such a grid as well.
We show that this is indeed the case in \cref{app:counterexample}.

\begin{lemma}\label{lem:Dk-faces}
    Let $k \ge 2$.
    In every upward planar drawing $\Gamma$ of $D_k$, each cycle $C_j$ bounds a face, and there exists a permutation $\pi$ of $[k]$ with $\pi(1) = 1$
    such that for each $i \in [k-1]$, the cycle $P_{\pi(i)} \cup P_{\pi(i+1)}$ bounds a face.
\end{lemma}
\begin{proof}
    We first show that each $C_j$ bounds a face.
    The underlying graph of $D_k$ does not contain any edges between non-consecutive vertices of $C_j$, so every edge of $D_k$ not in $C_j$ has an endpoint in $D_k - V(C_j)$.
    Clearly, $D_k - V(C_j)$ is connected, so it
    is entirely drawn in one of the two regions bounded by $\Gamma(C_j)$.
    The edges between $V(C_j)$ and $D_k - V(C_j)$ are drawn in the same region, and the other region is disjoint from $\Gamma$, and thus is a face bounded by $C_j$.

    Next, we define the permutation $\pi$.
    Since $C_1$ bounds a face, the edges $s x_1'$ and $s x_1^1$ appear consecutively in the rotation at $s$ in ${\Gamma}$.
    After possibly reflecting the plane in a vertical line (which preserves facial cycles and upward planarity),
    we may assume that the edge $s x_1^1$ appears directly after $s x_1'$ in the counter-clockwise order around $s$.
    Let $\pi \colon [k] \to [k]$ be the permutation with $\pi(1) = 1$ such that the counter-clockwise ordering of the edges around $s$ is $s x_1', s x_1^{\pi(1)}, \ldots, s x_1^{\pi(k)}$.

    The graph $\Theta \coloneqq P_1 \cup \cdots \cup P_k \subseteq D_k$ has $k$ faces bounded by cycles $P_{\pi(i)} \cup P_{\pi(i+1)}$ with $i \in [k-1]$ and the cycle $P_{\pi(k)} \cup P_1$ (if $k=2$, then $\Theta = P_1 \cup P_2$ is a cycle bounding two faces).
    
    Let $f_{\infty}$ denote the face of $\Theta$ bounded by $P_{\pi(k)} \cup P_1$ with the edge $s x_1'$ drawn in it.
    To complete the proof it suffices to show that all paths $Q_j$ are drawn inside $f_{\infty}$ as then the remaining
    faces of $\Theta$ bounded by the cycles $P_{\pi(i)} \cup P_{\pi(i+1)}$ with $i \in [k-1]$ are also faces of~$D_k$.
    This follows from the following two implications:
    \begin{enumerate}
        \item\label{item:firstt} for each $j \in [k+1]$, if the edge $x_{j-1}^1 x_j'$ of $Q_j$ is drawn inside $f_{\infty}$, then all edges of $Q_j$ are drawn inside $f_{\infty}$, and
        \item\label{item:secondd} for each $j \in [k]$, if the edge $x_j'' x_j^1$ of $Q_j$ is drawn inside $f_{\infty}$, then the edge $x_j^1 x_{j+1}'$ of $Q_{j+1}$ is drawn inside $f_{\infty}$.
    \end{enumerate}
    \Cref{item:firstt} follows from the fact that $Q_j$ intersects $\Theta$ only in its endpoints, and \cref{item:secondd} follows from the fact that the edges $x_j'' x_j^1$ and $x_j^1 x_{j+1}'$ are either the only two edges entering $x_j^1$ or the only two edges leaving $x_j^1$, and as such they must appear consecutively in the cyclic ordering around $x_j^1$.
    Since $e_j$ and $e_{j+1}$ are the other two edges, they are consecutive too, so both $x_j'' x_j^1$ and $x_j^1 x_{j+1}'$ lie in the same one of the two angles of $\Theta$ at $x_j^1$.
\end{proof}

Since permuting the paths $P_2, \ldots, P_k$ yields an automorphism of $D_k$,~\cref{lem:Dk-faces} allows us to assume that for each $i \in [k-1]$, the cycle $P_i \cup P_{i+1}$ bounds a face in an upward planar drawing of $D_k$.

\begin{lemma}\label{lem:Dk-angles}
    Let $k \ge 2$, and let $\Gamma$ be an upward planar drawing of $D_k$ in which the cycle $P_i \cup P_{i+1}$ bounds a face $f_i$ for each $i \in [k-1]$.
    Then, for each $i \in [k - 1]$,
    \begin{enumerate}[(i)]
        \item\label{item:inner} $f_i$ is an inner face of $\Gamma$,
        \item\label{item:small} the angle of $f_i$ at each vertex of $P_i$ is small, and
        \item\label{item:large} the angle of $f_i$ at each inner vertex of $P_{i+1}$ is large.
    \end{enumerate}
\end{lemma}
\begin{proof}
     Observe first that \eqref{item:small} implies \eqref{item:inner} and \eqref{item:large}.
     Indeed, the difference between the number of small and large angles in a face is $\pm 2$ by (UP3) of \cref{thm:angles}, so if all angles at the $k+2$ vertices of $P_i$ are small, then the remaining $k$ angles of $f_i$, which are at inner vertices of $P_{i+1}$, must be large, and since there are more small angles than large angles in $f_i$, it must be an inner face.
     So it suffices to show that \eqref{item:small} holds.

    By (UP2) of \cref{thm:angles}, if a vertex $v$ is not a source or a sink, then the angle between two consecutive edges at $v$ is small if
    both edges enter $v$ or both edges leave $v$.
    This shows that the angles of each $f_i$ at $s$ and $t$ are small, and the angle of $f_1$ at each vertex of~$P_1$ is~small.

    We proceed by induction on $i$.
    For the base case $i=1$, we already argued that the angle of~$f_1$ at each vertex of $P_1$ is small, so \eqref{item:small} holds.
    For the inductive step, let $i \in \{2, \ldots, k-1\}$, and suppose that \eqref{item:small} holds for $i-1$.
    Thus, \eqref{item:large} holds for $i-1$, so the angle of $f_{i-1}$ at each inner vertex $x_j^i$ of $P_i$ is large.
    Since $x_j^i$ is a source or a sink of degree 2 in $D_k$, by (UP1) of \cref{thm:angles} the angle of $f_i$ at each inner vertex $x_j^i$ of $P_i$ is small, as desired, and for the endpoints $s$ and $t$ of $P_i$, we already argued that the angle of $f_i$ at $s$ and $t$ is small.
    This completes the inductive step, and hence the proof.
\end{proof}

We can now prove~\cref{thm:Dk}.

\partialTwoTreeCounterexample*

\begin{figure}
    \centering
    \begin{subfigure}{0.495\textwidth}%
        \centering%
        \includegraphics[page=1]{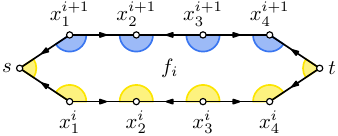}%
        \subcaption{}%
        \label{fig:Dk-angles-without-chord}
    \end{subfigure}%
    \begin{subfigure}{0.495\textwidth}
        \centering
        \includegraphics[page=2]{figures/Dk-angles-chord.pdf}
        \subcaption{}
        \label{fig:Dk-angles-with-chord}
    \end{subfigure}
    \caption{In \subref{fig:Dk-angles-without-chord} the face $f_i$ with small (yellow) and large (blue) angles highlighted and in \subref{fig:Dk-angles-with-chord} the faces $f$ and $f'$ for the candidate edge $x_1^ix_3^{i+1}$.
    Neither $f$ nor $f'$ fulfills (UP3) of \cref{thm:angles}.
    }
    \label{fig:Dk-angles-chord}
\end{figure}

\begin{proof}
    Let $G$ be an upward planar triangulation of minimum treewidth such that it contains~$D_k$ as a subgraph, with an upward planar drawing $\Gamma$.
    By \cref{le:no_vertices_needed}, there is such a triangulation with $V(G)=V(D_k)$.
    By \cref{lem:Dk-faces,lem:Dk-angles}, after reordering the paths, each $P_i\cup P_{i+1}$ bounds an inner face $f_i$ of $D_k$ with small angles along $P_i$ and large angles at the inner vertices of $P_{i+1}$ (see \cref{fig:Dk-angles-without-chord}).
    We claim that for each $i \in [k-1]$ and $j \in [k]$ there is an edge $x_j^ix_j^{i+1}$.
    Then, the paths $P_i-\{s,t\}$ and these edges form a $k \times k$ grid and, thus, $G$ has treewidth at least $k$ by \cref{obs:grid}.

    Let us now argue that these edges exist.
    Consider the vertex $x_j^{i+1}$ incident to the face~$f_i$.
    Recall that the angle of $x_j^{i+1}$ in $f_i$ is large.
    Thus, since there are no large angles in interior faces, $G$ contains an edge $x_j^{i+1}y$ that is directed in the opposite direction of the edges incident to $x_j^{i+1}$ in $D_k$.
    Consider the graph $D_k[V(P_i) \cup V(P_{i+1})] + x_j^{i+1}y$ with the upward planar drawing obtained by restricting $\Gamma$ to this subgraph and let $f$ and $f'$ be its two inner faces.
    Note that the angles at $x_j^{i+1}$ in $f$ and $f'$ are both flat as $x_j^{i+1}y$ is directed in the opposite direction of the edges at $x_j^{i+1}$ in $D_k$.
    If $y \in\{s,t\} \cup V(P_{i+1})$, the face bounded only by vertices of $P_{i+1}$ and $y$ contains at most one small angle (the one at $y$), as all angles at vertices of $P_{i+1}$ other than $x_j^{i+1}$ and possibly $y$ have large angles and the angle at $x_j^{i+1}$ is flat.
    This contradicts (UP3) of \cref{thm:angles}.
    Thus, $y = x_\ell^i$ for some $\ell \in [k]$.
    Assume without loss of generality that $f$ is the inner face that is incident to $s$.
    Then, $f$ has $j-1$ large angles (at the vertices $x_q^{i+1}$ with $q \in [j-1]$), $\ell+1$ small angles (at the vertices $x_q^{i}$ with $q \in [\ell]$ and~$s$), and one flat angle (at $x_j^{i+1}$), see~\cref{fig:Dk-angles-with-chord}.
    Note that the angle at $y$ in $f$ is small since the angle at $y$ in $f_i$ is small.
    Thus, by (UP3) of \cref{thm:angles}, we have that~$j=\ell$.
\end{proof}

\section{Triangulations of upward planar 2-trees}\label{sec:two-trees}

In this section, contrasting \cref{thm:Dk}, we show upward planar $2$-trees and graphs that admit an outerplanar and upward embedding are spanning subgraphs of upward planar triangulations of treewidth at most~$6$.
We start by showing this for upward planar $2$-trees.
Then, we use this result to show that the same is true for graphs that admit an outerplanar and upward embedding.
To do this, we show that every upward outerplanar graph is a subgraph of an upward planar $2$-tree (cf.\ \cref{le:outerplanar}).

We start by showing a rather technical statement that gives us that every upward planar $2$-tree is a subgraph of an upward planar graph where each inner face is bounded by two directed paths. 
We refer for the details of the proof to \cref{app:two-trees}.

\begin{lemma}[$\star$]\label{le:triangulate_2-trees}
    Let $G$ be an upward planar $2$-tree with a fixed upward planar embedding and an edge $st \in E(G)$ that is incident to the outer face.
    Then $G$ is a spanning subgraph of a graph $H$ with an upward planar embedding extending the planar embedding of $G$, such that the following hold:
    \begin{itemize}
        \item $st$ is incident to the outer face of $H$,
        \item each inner face of $H$ is bounded by two directed paths that share the same endpoints,
        \item the only small angles on the outer face of $H$ are incident to $s$ or $t$ and the angles at $s$ and $t$ in the outer face have the same labels in $H$ as in $G$,
        \item there is a tree decomposition of $H$ with width at most~$6$ that contains a bag with $s,t$, and all vertices with a large outer angle.
    \end{itemize}
\end{lemma}

\begin{proof}[Proof sketch.]
    We show a stronger statement by induction, which we do not need for the sake of this proof sketch.
    Consider the outermost vertex $v$ that is adjacent to $s$ and $t$ and let~$\Delta$ be the triangle induced by $s,t,v$.
    If there are vertices in the interior and the exterior of $\Delta$, we call induction on everything inside of $\Delta$ (including $s,t,v$), on everything outside of $\Delta$ (including $s,t,v$) and combine the resulting drawings by identifying the two copies of $s,t,v$, respectively.
    Thus, we may assume that either the interior or the exterior of $\Delta$ is empty.

    For the sake of this proof sketch, assume that the interior of $\Delta$ is empty.
    We decompose~$G$ into two graphs $G_{s,v}$ and $G_{t,v}$ (\cref{fig:2tree-sketch_children}) and call induction on them to obtain graphs $H_{s,v}$ and $H_{t,v}$.
    Then, we combine the upward planar embeddings of $H_{s,v},H_{t,v},$ and $\Delta$ to obtain an upward planar graph $H'$ (\cref{fig:2tree-sketch_H'}).
    Since each inner face of $H'$ has a corresponding inner face in $H_{s,v},H_{t,v},$ or $\Delta$, this gives us that each inner face is bounded by two directed~paths.

    \begin{figure}
        \centering
        \begin{subfigure}{0.33\textwidth}%
        \centering%
        \includegraphics[page=1]{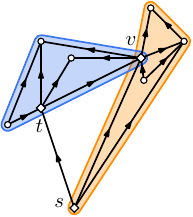}%
        \subcaption{}%
        \label{fig:2tree-sketch_children}
    \end{subfigure}%
    \begin{subfigure}{0.33\textwidth}
        \centering
        \includegraphics[page=2]{figures/2tree-sketch.pdf}
        \subcaption{}
        \label{fig:2tree-sketch_H'}
    \end{subfigure}
    \begin{subfigure}{0.33\textwidth}
        \centering
        \includegraphics[page=3]{figures/2tree-sketch.pdf}
        \subcaption{}
        \label{fig:2tree-sketch_H}
    \end{subfigure}
        \caption{In \subref{fig:2tree-sketch_children} the decomposition of $G$ into $G_{s,v}$ (orange) and $G_{t,v}$ (blue), in \subref{fig:2tree-sketch_H'} the graph $H'$, and
        in \subref{fig:2tree-sketch_H} the graph $H$.
        The added edges in each step are highlighted in red.
        }
        \label{fig:2tree-sketch}
    \end{figure}
    
    The graph $H'$ can still have a small angle at the outer face incident to the vertex $v$.
    If this is the case, we look at the closest vertices $u,w$ to both sides of $v$ on the outer face of $H'$ that are either $s$ or $t$ or have a large angle incident to the outer face and insert the edge $uw$ to obtain a graph $H$ (\cref{fig:2tree-sketch_H}).
    It is then left to argue that $H$ is upward planar, the angles at $s$ and $t$ on the outer face did not change and $H$ has an appropriate tree decomposition.
    We show the first using the angle characterization from \cref{thm:angles} and the second follows from a stronger induction hypothesis.
    The tree decomposition is then a straightforward construction.
\end{proof}

We are now ready to prove~\cref{thm:2-trees}.

\twoTrees*
\begin{proof}
    If $G$ is a triangle, take $H=G$.
    Otherwise, fix an upward planar embedding of $G$ and let $st$ be an outer edge such that neither endpoint has a small outer angle.
    Such an edge exists, as otherwise the outer face of $G$ would have at least as many small outer angles as large outer angles.
    By \cref{le:triangulate_2-trees_appendix}, there is a supergraph $G'$ of $G$ with $V(G')=V(G)$ such that the only small outer angles are at $s$ and $t$.
    Since $s$ and $t$ have the same outer angle in $G$ and $G'$, there is no small outer angle in~$G'$.
    Hence, by (UP3) of \cref{thm:angles}, $G'$ has precisely two large outer angles.
    In particular, the outer face of $G'$ is bounded by two directed paths.
    Since every inner face is bounded by two directed paths as well, this gives us that $G'$ has a unique source $a$ and a unique sink $b$, both of which are incident to the outer face of $G'$.

    Now, if $ab \notin E(G')$, we add this edge to $G'$.
    Clearly, this maintains upward planarity, as we can insert this in the outer face of $G'$.
    By \cref{le:triangulate_2-trees}, there is a bag that contains both~$a$ and $b$ as they both have large outer angles.
    Thus, adding $ab$ to $G'$ does not increase the treewidth of~$G'$ beyond~$6$.
    Then, by \cref{thm:uniqueSourceUniqueSink}, there is an upward planar triangulation $H$ of~$G'$ that has treewidth $\max\{3,\tw(G')\}\le 6$.
\end{proof}

Finally, let us conclude this section by proving~\cref{thm:outerplanar}.

\outerplanar*

To do this, we show that every such graph is a subgraph of an upward planar $2$-tree.
\cref{thm:outerplanar} then follows immediately from \cref{le:no_vertices_needed} and \cref{thm:2-trees}.

\begin{lemma}\label{le:outerplanar}
    Every upward outerplanar graph $G$ is a subgraph of an upward planar $2$-tree.
\end{lemma}

\begin{proof}
    By \cite[Lemma~2]{frati2014}, there is a biconnected upward outerplanar graph $H$ that is a supergraph of $G$.
    We take any straight-line upward outerplanar embedding of $H$ and triangulate the inner faces.
    We can do this by taking any straight-line triangulation of the polygon bounding the face and then directing the edges from bottom to top.\footnote{If there are two vertices with the same $y$-coordinate, we rotate the polygon slightly.}
    It is well-known that such a straight-line triangulation of a simple polygon exists, see, e.g.,~\cite[Theorem~3.1]{triangulating_polygon}.
    Then, $H$ is an edge-maximal outerplanar graph and, thus, an upward planar $2$-tree.
\end{proof}

\section{Upward planar triangulations and planar treewidth}\label{sec:planar}

We now consider the question of deciding whether an upward planar digraph can be triangulated while preserving its treewidth. 
Let $G$ be an upward planar digraph with treewidth~$k \geq 3$ and a unique source $s$ and a unique sink $t$. 
By~\cref{thm:uniqueSourceUniqueSink}, the minimum treewidth of an upward planar triangulation of~$G$ is either $k$ or $k+1$.
How difficult is it to decide whether treewidth~$k$ suffices?
We relate this question to \textsc{Planar Treewidth}, which asks whether a given planar graph has treewidth at most a specified integer.

\thmComplexityEquivalence*

\begin{proof}[Proof sketch.]
    Let $H$ be the underlying graph of~$G$.
    By~\cref{thm:uniqueSourceUniqueSink}, treewidth~$k$ suffices precisely when $\operatorname{tw}(H+st)\leq k$.
    Since $H+st$ is planar, this is an instance of \textsc{Planar Treewidth}.
    If $k$ is not given, we first determine it by binary search on~$H$.

    Conversely, we compute the treewidth of a planar graph by testing whether certain edge additions increase the treewidth.
    For each such test, we give the current graph an upward planar orientation whose unique source and sink are the endpoints of the proposed edge.
    By~the same characterization, adding the edge increases treewidth by one precisely when this orientation admits no treewidth-preserving triangulation.
\end{proof}

\section{The complexity of upward planar triangulation}\label{sec:triangulation-hardness}

In the previous section, we shed light on a connection between \textsc{Planar Treewidth} and \textsc{Upward Planar Triangulation} in case of an $st$-upward planar graph.
Complementarily, if the given graph has more than a single source and a single sink, we can precisely determine the computational complexity of our problem.

\thmNPCompleteness*

\begin{proof}[Proof sketch.]
We reduce from \textsc{Circulating Orientation}~\cite{DBLP:journals/siamdm/JansenKKLMS26} on a weighted plane triangulation~$P$.
To express weight balance at each vertex $x$ as an angle sum around a face, we use its dual face~$F_x$.
We orient the edges of the dual so that its given embedding admits an upward drawing with a single source and a single sink. 
For each positive-weight edge $e=xy$, its dual arc $u\to v$ separates $F_x$ from~$F_y$.
We replace this arc by a tendril with poles $u$ and~$a_e$ followed by internally disjoint $a_ev$ paths whose arc directions alternate, as visualized in~\cref{fig:tendrils}.
For a sufficiently large integer~$M$, the tendril encodes $x\to y$ by contributing $-2Mw(e)$ to $F_x$ and $+2Mw(e)$ to~$F_y$; reflecting it encodes $y\to x$~\cite{DBLP:journals/siamcomp/GargT01}.

\begin{figure}[htb]
\captionsetup[subfigure]{justification=centering}%
    \centering
    \begin{subfigure}{0.4\textwidth}%
        \centering
        \includegraphics[page=1]{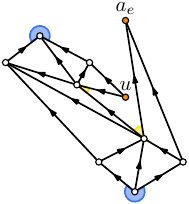}
        \subcaption{}
        \label{fig:T1}
    \end{subfigure}%
    \begin{subfigure}{0.6\textwidth}%
        \centering
        \includegraphics[page=2]{figures/tendrils.pdf}
        \subcaption{}
        \label{fig:T1_and_path}
    \end{subfigure}%
    \caption{\subref{fig:T1} The tendril $T_1$ with source pole $u$ and sink pole $a_e$.
\subref{fig:T1_and_path} Its reflection with three paths illustrating the alternating arc
directions between $a_e$ and $v$. Blue and yellow mark large and small
angles, respectively. In this drawing, each outermost alternating path
has one large and one small angle on its exposed side.}
    \label{fig:tendrils}
\end{figure}

The paths can cancel their tendril's contribution on both faces, so every instance yields an upward planar input.
A circulation already balances the tendrils around each face. We can then triangulate with a single arc $a_e\to v$ in place of each set of paths and reinsert the paths within treewidth~$k$.
Conversely, any upward triangulation of treewidth at most~$k$ contains an undirected $a_ev$ path of at most~$k$ edges in each such region.
Keeping one per region leaves too few other angles to offset even one unit of weight imbalance, scaled to~$2M$. Thus the encoded orientation balances at every vertex of~$P$.
Finally, attaching a suitably oriented $k\times k$ grid along one edge makes the input treewidth exactly~$k$ and preserves the answer.
\end{proof}

\bibliography{references}

\section*{AI disclosure}
The paper is based on ideas developed by the authors.
However, they used AI tools to discuss, check, and improve several parts of the paper, including the proofs.
The initial idea for the \NP-hardness reduction was found by AI, but was verified and fully rewritten and simplified by the authors.
All text and all mathematical proofs were written by the authors, who take full responsibility for it.

\newpage
\appendix
\crefalias{section}{appendix}

\section{Omitted details from~\texorpdfstring{\cref{sec:counterexample}}{Section 4}}
\label{app:counterexample}

In this section, we give a proof that the graph $D_k$ is upward planar for every $k \ge 2$ and show that a slightly stronger statement than \cref{thm:Dk} holds.

\begin{lemma}
    For every integer $k \ge 2$, the graph $D_k$ is upward planar.
\end{lemma}

\begin{proof}
    Consider a planar embedding of $D_k$ where for each $i \in [k-1]$ the cycle induced by the vertices of $P_i$ and $P_{i+1}$ bounds an inner face of $D_k$ and each cycle $C_j$ with $j \in [k+1]$ bounds an inner face as well.
    The resulting embedding for $k=4$ is depicted in \cref{fig:Dk-upward-appendix}.
    Note that the embedding is bimodal.

    Our goal is to find an angle assignment for this embedding that fulfills (UP0) -- (UP3) of \cref{thm:angles}.
    Then, it follows immediately that $D_k$ is upward planar.
    For each vertex $v$ that is not a source or sink, we label each flat angle at $v$ flat and each other angle small.
    Consider now the sources and sinks of $D_k$.
    These are precisely the vertices $x_i^{j+1}$ with $i \in [k]$ and $j \in [k-1]$ and the vertices $x_\ell',x_\ell''$ with $\ell \in [k+1]$.
    Since each of these vertices has degree~$2$, we have to label one angle at each of them large and the other one small.
    For each $j \in [k-1]$, we label the angle at $x_i^{j+1}$ in the face bounded by $P_{j}$ and $P_{j+1}$ large and the other angle small.
    For the vertices $x_\ell',x_\ell''$, we label the angle in the outer face large and the other one small.
    For $k=4$ this results in the angle labeling depicted in \cref{fig:Dk-upward-appendix}.

    \begin{figure}[htb]
        \centering
        \includegraphics{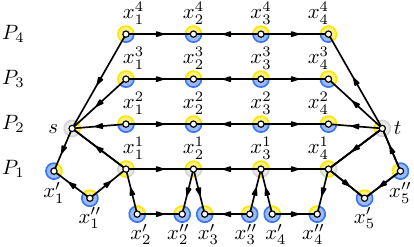}
        \caption{The angle labeling for $k=4$.
        Small angles are depicted in yellow, flat angles are depicted in gray, and large angles are depicted in blue.}
        \label{fig:Dk-upward-appendix}
    \end{figure}

    We labeled the angles at each vertex such that (UP0) -- (UP2) of \cref{thm:angles} are fulfilled.
    That is, it remains to verify (UP3), i.e., that each inner face has $2$ small angles more than large angles and the outer face has two large angles more than small angles.
    Each inner face bounded by a cycle $C_j$ is assigned no large angle, two flat angles, and two small angles.
    Every other inner face is bounded by paths $P_i$ and $P_{i+1}$ for some $i \in [k-1]$.
    Each vertex $x_j^i$ with $j \in [k]$ contributes a small angle, each vertex $x_j^{i+1}$ contributes a large angle, and $s$ and $t$ contribute small angles.
    Thus, each such face is assigned $k+2$ small angles and $k$ large angles.
    Finally, the outer face is assigned small angles at the vertices $x_j^1$ and $x_j^k$ for all $j \in [k]$, flat angles at $s$ and $t$, and large angles at the vertices $x_\ell'$ and $x_\ell''$ for all $\ell \in [k+1]$.
    Thus, the outer face is assigned $2k$ small angles and $2k+2$ large angles and (UP3) is indeed fulfilled, giving us that $D_k$ is upward planar.
\end{proof}

Let us now come to the strengthening of \cref{thm:Dk}.

\begin{theorem}\label{thm:Dk_grid}
    For every integer $k \ge 2$, there exists an upward planar partial $2$-tree $D_k$ such that for every triangulated upward planar graph $G$ which contains $D_k$ as a subgraph, the underlying graph of $G$ contains a subdivision of the $k \times k$ grid as a subgraph.
    In particular, every triangulation of $D_k$ has treewidth at least $k$.
\end{theorem}

\begin{proof}
    Let $G$ be a triangulated upward planar graph which contains $D_k$ as a subgraph, with an upward planar drawing $\Gamma'$.
    Let $\Gamma$ be the restriction of $\Gamma'$ to $D_k$.
    By \cref{lem:Dk-faces}, we may assume (after permuting the paths $P_2, \ldots, P_k$) that for each $i \in [k-1]$, the cycle $Z_i \coloneqq P_i \cup P_{i+1}$ bounds a face $f_i$ in $\Gamma$, and by \cref{lem:Dk-angles}, the face $f_i$ is inner.
    Let $i \in [k-1]$.
    We denote by $\Delta_i$ the closed disk obtained as the union of $f_i$ and its boundary, we denote by $G_i$ the subgraph of $G$ induced by the edges and vertices that are drawn in $\Delta_i$, and we denote by $\Gamma'_i$ the restriction of $\Gamma'$ to $G_i$.
    We define a \defn{chord} in $G_i$ as a directed path $z_0 \to \cdots \to z_{\ell}$ with $\ell \ge 1$ in $G_i$ such that $z_0,z_\ell$ lie on $Z_i$, and no edge or inner vertex lies in $Z_i$.
    For $j \in [k]$ and $x=x_j^{i+1}$, an \defn{$x$-chord} is defined as a chord $z_0 \to \cdots \to z_{\ell}$ in $G_i$ such that $z_\ell = x$ if $j$ is odd and $z_0 = x$ if $j$ is even.

    \begin{claim*}
       Let $i \in [k-1]$, $j \in [k]$, and $x=x_j^{i+1}$.
       Then there exists an $x$-chord and in every $x$-chord, the endpoint distinct from $x$ is $x_j^i$.
    \end{claim*}
    \begin{claimproof}
    We assume without loss of generality that $j$ is odd as the arguments for even $j$ are symmetric.

    We first show that there exists an $x$-chord.
    Let $R_0 = (z_0 \to \cdots \to z_{\ell})$ be a maximal directed path in $G_i$
    which ends in $z_\ell = x$.
    By maximality, $z_0$ is a source of $G_i$, so the angle of $\Gamma_i'$ at $z_0$ between the leftmost and the rightmost edge leaving $z_0$ is large (as pointed out in \cref{sec:preliminaries}).
    The inner faces of $\Gamma_i'$ are faces of $\Gamma'$ and thus triangles, which have no large angles, so this angle belongs to the outer face of $\Gamma_i'$, whose boundary is $Z_i$; hence $z_0 \in V(Z_i)$.
    Moreover, $z_0 \neq x$: the angle of the outer face of $\Gamma_i'$ at $x$ is the angle between the two edges of $P_{i+1}$ at $x$ outside $\Delta_i$, which is small since the other angle of $\Gamma(Z_i)$ at $x$ is the large angle of $f_i$ (by \cref{lem:Dk-angles}).
    Thus $\ell \ge 1$, and we let $\alpha$ be the largest index in $\{0, \ldots, \ell-1\}$ with $z_\alpha \in V(Z_i)$.
    Then $R = (z_\alpha \to \cdots \to z_\ell)$ is an $x$-chord: by the choice of $\alpha$, no inner vertex of $R$ lies on $Z_i$; the last edge of $R$ enters $x$, whereas both edges of $Z_i$ at $x$ leave $x$; and every other edge of $R$ has an endpoint outside $Z_i$.

    Now, let $R = (z_0 \to \cdots \to z_{\ell})$ be an $x$-chord in $G_i$, so that $\ell \ge 1$, $z_0 \in V(Z_i)$, $z_\ell = x$, and no edge or inner vertex of $R$ lies on $Z_i$.
    We need to show that $z_0 = x_{j}^{i}$.
    For this, we will count small and large angles in an inner face of $Z_i \cup R$.
    Let $\Gamma^*$ denote the drawing of $Z_i \cup R$ obtained as a restriction of $\Gamma_i'$.
    
    Towards a contradiction, suppose that $z_0 \in V(P_{i+1})$.
    Let $j' \in \{0, \ldots, k+1\}$ be such that $z_0 = x_{j'}^{i+1}$.
    Since $\ell \ge 1$, we have $j' \neq j$.
    Let $P_{i+1}^*$ denote the subpath of $P_{i+1}$ between $z_0$ and $z_\ell$, let $C \coloneqq R \cup P_{i+1}^*$, and let $f$ denote the inner face of $\Gamma^*$ bounded by $C$.
    The angle of $f$ at~$x$ is flat because the two edges of $C$ incident to $x$ are an edge of $P_{i+1}^*$ leaving $x$ and an edge of $R$ entering $x$.
    Further, the angles of~$f$ at all inner vertices of $R$ are flat, and the angles of $f$ at all inner vertices of $P_{i+1}^*$ are large because the angles of $f_i$ at these vertices are large (by \cref{lem:Dk-angles}).
    Regardless of the type of the angle of $f$ at $z_0$, this contradicts (UP3) of \cref{thm:angles}, by which the number of small angles exceeds the number of large angles by two in an inner face.
    
    Therefore we may assume that $z_0 \not \in V(P_{i+1})$, so $z_0$ is an inner vertex of $P_i$.
    Let $j' \in [k]$ be such that $z_0 = x_{j'}^i$.
    Let $P_{i+1}^*$ denote the subpath of $P_{i+1}$ between $s$ and $z_{\ell}$, and let $P_i^*$ denote the subpath of $P_{i}$ between $s$ and $z_0$.
    Let $C \coloneqq R \cup P_{i+1}^* \cup P_i^*$, and let $f$ denote the inner face of $\Gamma^*$ bounded by $C$.
    Similarly as in the case $z_0 \in V(P_{i+1})$, the angles of $f$ at the vertex $z_\ell$ and all inner vertices of $R$ are flat.
    For each inner vertex $y$ of the path $P_{i+1}^* \cup P_i^*$,
    the type of the angle of $f$ at $y$ is the same as the type of the angle of $f_i$ at $y$: by \cref{lem:Dk-angles}, the angle of $f$ at each inner vertex of $P_{i+1}^*$ is large, and the angle of $f$ at $s$ and each inner vertex of $P_{i}^*$ is small.
    Let us argue that also the angle of $f$ at $z_0$ is small.
    By \cref{lem:Dk-angles}, the angle of $f_i$ at $z_0$ is small.
    Since the edge of $R$ incident to $z_0$ leaves $z_0$ and is drawn inside $\Delta_i$,
    $z_0$ must be a source in $Z_i$ and in $G_i$, so the angle of $f$ at $z_0$ must also be small.
    
    In total, $f$ has $|V(P_{i+1}^*)| - 2$ large angles
    and $|V(P_i^*)|$ small angles.
    Since, by (UP3) of \cref{thm:angles}, the number of small angles exceeds the number of large angles by exactly two, we have
    $|V(P_i^*)| = |V(P_{i+1}^*)|$, so $j' = j$ as claimed.
    \end{claimproof}

    We can now construct a subgraph of $G$ whose underlying graph is isomorphic to a subdivision of the $k \times k$ grid.
    In this subgraph, each $x_j^i$ with $i, j \in [k]$ will correspond to the vertex $(i, j)$ of the grid.
    
    For each $i \in [k-1]$ and each $j\in[k]$, let $R_{i, j}$ be an $x_j^{i+1}$-chord.
    By our claim,
    the endpoints of $R_{i, j}$ are $x_j^{i+1}$ and $x_j^{i}$.
    For each $i \in [k]$ and each $j\in[k-1]$, let $P_{i, j}$ denote the length-1 subpath of $P_i$ between $x_j^{i}$ and $x_{j+1}^i$.
    Hence it suffices to show that all paths $R_{i, j}$ and $P_{i, j}$ are pairwise internally disjoint, as then
    the subgraph
    \[
      \bigcup_{i=1}^k\bigcup_{j=1}^{k-1} P_{i, j} \cup \bigcup_{i=1}^{k-1}\bigcup_{j=1}^{k}R_{i, j}
    \]
    of $G$ is isomorphic to a subdivision of the $k \times k$ grid.

    Suppose towards a contradiction that an inner vertex $z$ of a path $R_{i, j}$ or $P_{i, j}$ belongs to another path $R_{i', j'}$ or $P_{i', j'}$.
    Since $P_{i, j}$ has length 1, $z$ must be an inner vertex of $R_{i, j}$.
    Hence $z$ is drawn in the interior of $\Delta_i$.
    Since the interiors of the disks $\Delta_1, \ldots, \Delta_{k-1}$ are distinct faces of $\Gamma$, the vertex $z$ does not lie on any path $P_{i'}$ or $R_{i', j'}$ with $i' \neq i$.
    Thus $z$
    is an inner vertex of $R_{i, j}$ which belongs also to a path $R_{i, j'}$ with $j' \neq j$.
    Without loss of generality, $z$ is a vertex closest to $x_j^{i+1}$ in $R_{i, j}$ with this property, i.e.\ the subpath of $R_{i, j}$ between $x_j^{i+1}$ and
    $z$ has no inner vertices on $R_{i, j'}$.
    This will allow us to construct an $x_j^{i+1}$-chord $R$ whose endpoint distinct from $x_j^{i+1}$ is not $x_j^i$ but one of the endpoints of $R_{i, j'}$, which will lead to a contradiction.

    The path $R$ is obtained as the union of the subpath of $R_{i, j}$ between $x_{j}^{i+1}$ and $z$ and the subpath of $R_{i, j'}$ between $z$ and $x_{j'}^{i'}$ where $i' = i$  if $j$ has the same parity as $j'$, and $i' = i+1$ otherwise (this way the directions of the subpaths agree at $z$, and all inner vertices of $R$ lie in the interior of $\Delta_i$).
    The path $R$ is an $x_j^{i+1}$-chord whose endpoint distinct from $x_j^{i+1}$ is $x_{j'}^{i'} \neq x_j^i$, contradicting the claim.
    This contradiction shows that all paths $P_{i, j}$ and $R_{i, j}$ are pairwise internally disjoint, and thus the underlying graph of $G$ has a subgraph isomorphic to a subdivision of the $k\times k$ grid, as desired.
    By \cref{obs:grid}, the treewidth of $G$ is at least $k$, which completes the proof.
\end{proof}

\section{Omitted details from~\texorpdfstring{\cref{sec:two-trees}}{Section 5}}
\label{app:two-trees}

In this section, we prove \cref{le:triangulate_2-trees} from \cref{sec:two-trees}.
To do this, we show a slightly stronger statement by induction.
\cref{le:triangulate_2-trees} then follows immediately from \cref{le:triangulate_2-trees_appendix}.

At a vertex on the outer boundary, we call its angle in the outer face its \defn{outer angle}.
Let $G$ be a biconnected upward planar graph with a fixed embedding and let $x$ be a vertex incident to the outer face.
We list the incident edges of $x$ counterclockwise, starting with the edge that has the outer face on its right side (looking from $x$).
The \defn{type} $\tau_G(x)$ is the number of maximal consecutive blocks in this list in which the edges all enter $x$ or all leave $x$.
We can make the following observation.

\begin{observation}\label{obs:boundary_type}
    Let $x$ be a vertex on the outer face of a biconnected upward planar graph~$G$.
    \begin{enumerate}[(a)]
        \item\label{item:type_bimodal} The vertex $x$ is bimodal if and only if $\tau_G(x) \leq 3$.
        \item\label{item:type_insertion} Adding an edge $x\to y$ to $G$ does not change the type of $x$ if $x \to y$ is adjacent to an edge $x \to z$ in the list of edges incident to $x$ ordered as described before.
        Similarly, adding an edge $y \to x$ to $G$ does not change the type of $x$ if $y \to x$ is adjacent to an edge $z \to x$ in the list of edges incident to $x$ ordered as described before.
    \end{enumerate}
\end{observation}

We are now ready to prove \cref{le:triangulate_2-trees_appendix}.

\begin{lemma}\label{le:triangulate_2-trees_appendix}
    Let $G$ be an upward planar $2$-tree with a fixed upward planar embedding and an edge $st \in E(G)$ that is incident to the outer face.
    Then $G$ is a spanning subgraph of a graph $H$ with an upward planar embedding extending the planar embedding of $G$, such that the following hold:
    \begin{itemize}
        \item every triangular face $f$ of $G$ is a face of $H$ with $f$ being an inner face of $H$ if and only if it is an inner face of $G$,
        \item each inner face of $H$ is bounded by two directed paths that share the same endpoints,
        \item $st$ is incident to the outer face of $H$ and $\tau_H(x)=\tau_G(x)$ for $x\in\{s,t\}$,
        \item the only small angles on the outer face of $H$ are incident to $s$ or $t$ and the outer angles at $s$ and $t$ have the same labels in $H$ as in $G$,
        \item there is a tree decomposition of $H$ with width at most~$6$ that contains a bag with $s,t$, and all vertices with a large outer angle.
    \end{itemize}
\end{lemma}
\begin{proof}
    We induct on the number of vertices of $G$.
    For this, let $v$ be the outermost vertex that is adjacent to $s$ and $t$, i.e., there is no vertex $v' \neq v$ that is adjacent to both $s$ and $t$ such that $v$ is in the interior of the triangle induced by $s,t,$ and $v'$.
    If $G$ consists only of these vertices, the statement clearly holds.
    Otherwise, our goal is to decompose the graph into up to~$3$ parts on which we call induction.

    Consider the triangle $\Delta$ that is induced by $s,t,$ and $v$ and let $G_O$ be the graph induced by the vertices in the exterior of $\Delta$ as well as $s,t,$ and $v$.
    Analogously, let $G_I$ be the graph induced by the vertices in the interior of $\Delta$ as well as $s,t,$ and $v$.
    Both $G_I$ and $G_O$ are upward planar $2$-trees.
    We claim that we may assume that either $G_I$ or $G_O$ consists only of the vertices $s,t,$ and $v$.
    If this is not the case, call induction on $G_I$ and $G_O$, both with regard to the edge $st$, to obtain augmentations $H_I$ and $H_O$ of $G_I$ and $G_O$, respectively.
    Clearly, we can identify the two copies of $\Delta$ to obtain an upward planar graph $H$.

    In both $G$ and $H$, the edges inside $\Delta$ at its lowest vertex all leave it, and those at its highest vertex all enter it.
    At the middle vertex the two triangle edges have opposite directions, so bimodality gives exactly one change of direction between them inside $\Delta$.
    Thus, inserting the interior only extends existing direction blocks at $s$ and $t$ in either drawing. Their types therefore agree by \cref{obs:boundary_type}(\labelcref{item:type_insertion}) and induction on $G_O$.
    Each inner face of~$H$ is an inner face in one of $H_I$ or $H_O$, and its outer face and designated bag are those of $H_O$.
    The outer angles at $s$ and $t$ are those of $H_O$, whose labels agree by induction with those in~$G_O$ and hence in $G$.
    Every triangular face of $G$ is a triangular face of $H$ by induction.

    Finally, it is well known that for a clique $C$ in a graph $G$ (see, e.g.,~\cite[Lemma~3.1]{clique_in_bag}), every tree decomposition of $G$ has a bag that contains every vertex of $C$.
    Thus, the tree decompositions of $H_O$ and $H_I$ that we obtained by induction contain bags $X_O$ and $X_I$, respectively, that both contain $\Delta$.
    To obtain a suitable tree decomposition of $H$, we take the union of these two tree decompositions and make the two vertices corresponding to $X_O$ and~$X_I$ adjacent.
    This gives us that $H$ fulfills the statement of this lemma.

    Assume now that one side of $\Delta$ is empty.
    We decompose $G$ into three parts, which we call the \defn{children} of $G$.
    Namely, for $xy \in \{st,sv,tv\}$ let $G_{x,y}$ be the graph induced by all vertices $u \in V(G)$ such that $u$ and  $z$ are not in the same component of $G - \{x,y\}$ with $z$ being the vertex incident to $\Delta$ that is neither $x$ nor $y$.
    In particular, $G_{x,y}$ contains the vertices $x$ and~$y$.
    Each child $G_{x,y}$ is an edge or a smaller $2$-tree and intersects the other children $G_{x',y'}$ only at the ends of its root edge $xy$.
    If $\Delta$ bounds an inner face, $G_{st}$ is just $st$. 
    For an example see \cref{fig:partition_2tree}.
    Except for the case that a child $G_{x,y}$ consists of a single edge, each child is an upward planar $2$-tree.

    \begin{figure}
    \captionsetup[subfigure]{justification=centering}%
        \centering
        \begin{subfigure}{0.49\textwidth}
            \centering
            \includegraphics[page=1]{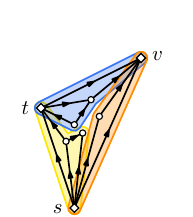}
            \subcaption{}
            \label{fig:delta_outer}
        \end{subfigure}
        \hfill
        \begin{subfigure}{0.49\textwidth}
            \centering
            \includegraphics[page=2]{figures/partitioning_2tree.pdf}
            \subcaption{}
            \label{fig:delta_inner}
        \end{subfigure}
        \caption{An example for the children $G_{s,v}$ (orange), $G_{t,v}$ (blue), and $G_{s,t}$ (yellow) if $\Delta$ bounds the outer face \subref{fig:delta_outer} and if $\Delta$ bounds an inner face \subref{fig:delta_inner}.}
        \label{fig:partition_2tree}
    \end{figure}

    Apply induction to the children $G_{s,v},G_{t,v},$ and $G_{s,t}$, rooted at their respective edges, to obtain augmentations $H_{s,v},H_{t,v},$ and $H_{s,t}$.
    If a child $G_{x,y}$ consists of a single edge, instead set $H_{x,y} = G_{x,y}$, assign each endpoint a large outer angle, and take a single bag containing its endpoints as its tree decomposition.
    Glue the augmented children $H_{s,v},H_{t,v},$ and $H_{s,t}$ along $\Delta$ in their original positions to obtain a planar graph $H'$.
    Besides the children's inner faces, the union has two faces.
    One is bounded by $\Delta$ which we call $f_\Delta$.
    The other, denoted by $f_o$, follows the outer boundary of each child from one root endpoint to the other along the side facing away from $\Delta$.
    Thus, $f_o$ is the outer face of~$H'$ if $\Delta$ bounds an inner face of $H'$ and vice versa.

    Our goal is to show that $H'$ is upward planar by using \cref{thm:angles}.
    To do this, we need to show that $H'$ is biconnected, bimodal, and that there is an angle labeling satisfying (UP0)--(UP3).
    The graph is biconnected since it contains the spanning $2$-tree $G$.
    Every vertex outside $\{s,t,v\}$ inherits bimodality from its child.
    For a vertex $x\in\{s,t,v\}$, since $\tau_{H_{x,y}}(x)=\tau_{G_{x,y}}(x)$, we get that $\tau_{H'}(x)=\tau_G(x)$.
    Then, by \cref{obs:boundary_type}(\labelcref{item:type_bimodal}), $x$ is bimodal.

    Let us now come to the assignment of angle labels.
    At every vertex except $s,t,v$, keep all angle labels of its child, including the outer label on $f_o$ when the vertex is incident to $f_o$.
    At each vertex $x\in\{s,t,v\}$, keep the labels of the children's inner faces and label the angles of $f_\Delta$ and $f_o$ as in the corresponding faces of $G$.
    In particular, the outer angle at $x$ keeps its label from $G$.
    Note that since $\tau_{H'}(x)=\tau_G(x)$, the outer edges incident to $x$ have the same directions in $H'$ and in $G$.
    Furthermore, $x$ is a source or sink in $H'$ if and only if it is a source or sink in $G$.
    Since the child's outer label at $x$ is preserved by induction, the number of large angles at $x$ on its inner faces is preserved as well.
    This gives us that we can indeed assign the outer angle of $x$ the same label as in $G$.
    Thus, the assignment of labels fulfills (UP0), (UP1), and (UP2) of \cref{thm:angles}.
    Let us now address (UP3).
    All inner faces except possibly $f_\Delta$ or $f_o$ fulfill (UP3) as they inherit their labels from a child.
    The face $f_\Delta$ fulfills (UP3) since it inherits its labels from $G$.
    Finally, since all vertices are assigned the correct angles and we already know that each except possibly $f_o$ is assigned the correct angles, we get that $f_o$ is assigned the correct angles as well~\cite[Lemma~15]{DBLP:journals/siamcomp/BertolazziBMT98} (see also~\cite[Lemma~5]{DBLP:journals/algorithmica/BertolazziBLM94}).
    Thus, by \cref{thm:angles}, $H'$ has an upward drawing realizing this assignment.

    Next, our goal is to ensure that the outer face of $H'$ has no small angles except possibly at the vertices $s$ and $t$.
    To do this consider the set $L$ of $s,t,v$ and all vertices with a large angle in $f_o$.
    Every vertex incident to $f_o$ outside $L$ inherits its child's outer angle, which cannot be small by induction or large by the definition of $L$, so it is flat.
    Call two vertices in~$L$ neighbors if they are consecutive along the boundary of $f_o$ in the cyclic order of vertices in $L$.
    If $f_o$ is the outer face, the only vertex other than $s$ and $t$ that can have a small angle is $v$.
    If $v$ has no small angle, take $H=H'$.
    If it does, there are at least three large outer angles, so there are at least four vertices in $L$.
    In particular, at least one neighbor of $v$ in $L$ is neither $s$ nor $t$.
    In the following, we refer to this neighbor as $z_1$ and to the vertex $v$ as $z_2$.
    If $f_o$ is an inner face, only $s,t,$ and $v$ can have small angles in $f_o$, so it has at most one large angle.
    If such an angle exists, denote its vertex by $z_1$, otherwise, $f_o$ has precisely two small angles and is thus bounded by two directed paths.
    In the latter case, we do not have to do anything and take $H=H'$.
    In the prior case, since every vertex of the outer triangle already has a flat or large outer angle we have $z_1 \notin \{s,t,v\}$.
    In this case $s,t,v$ all have small angles in $f_o$, and we take either marked neighbor of $z_1$ as $z_2$.
    Finally, let $z_3$ be the neighbor of $z_2$ in~$L$ that is not $z_1$ and obtain $H$ by the following insertion.
    For a depiction of this see~\cref{fig:remove_small angle}.

    \begin{figure}
        \centering
        \begin{subfigure}{0.495\textwidth}
            \centering
            \includegraphics[page=1]{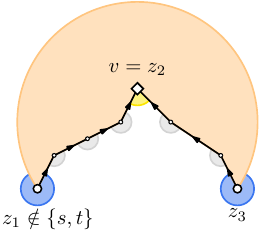}
            \subcaption{}
        \end{subfigure}
        \begin{subfigure}{0.495\textwidth}
            \centering
            \includegraphics[page=2]{figures/remove_small_angle.pdf}
            \subcaption{}
        \end{subfigure}
        \caption{The vertices $z_1$ and $z_3$ are connected to $z_2$ by directed paths.
        Small angles are depicted yellow, flat angles are depicted gray, and large angles are depicted blue.}
        \label{fig:remove_small angle}
    \end{figure}

    Suppose that $z_1$ is a source (the sink case follows by reversing all edge directions).
    Along the boundary segment $z_1,\dots,z_2,\dots,z_3$ all intermediate vertices other than $z_2$ have flat angles. 
    Since the angle at $z_2$ is small, the two paths from $z_1$ and $z_3$ to $z_2$ are both directed towards $z_2$.
    Add the edge $z_3 \to z_1$ in $f_o$ close to this boundary segment, so that together they bound a new inner face.
    Note that $st$ stays incident to the outer face.
    Furthermore, note that $z_1$ and $z_3$ are part of different children and not both are incident to $\Delta$.
    Thus, the edge $z_3 \to z_1$ we just inserted was not present before.
    At $z_3$ the new edge lies next to the first edge of the path toward $z_2$.
    Both leave $z_3$, so if $z_3 \in \{s,t\}$, its type is preserved by \cref{obs:boundary_type}(\labelcref{item:type_insertion}).
    As $z_1\notin\{s,t\}$, the types of $s$ and $t$ are preserved.
    At $z_1$ the edge $z_3 \to z_1$ splits the large angle into two flat angles.
    At $z_3$ the edge $z_3 \to z_1$ and the outer edge toward $z_2$ are both outgoing, so we label their angle in the new inner face small and give the angle in the remainder of $f_o$ the old label at $z_3$.
    All other angles keep their labels, so the embedding remains bimodal and (UP0)--(UP2) hold.
    The new inner face has two small angles, at $z_2$ and $z_3$, and all its other angles are flat.
    In the remainder of $f_o$, the large angle at $z_1$ becomes flat and the small angle at $z_2$ disappears, so the difference between the numbers of small and large angles stays the same.
    Thus (UP3) holds on both faces, and \cref{thm:angles} gives an upward planar drawing of $H$ realizing these labels.
    An insertion in an inner face preserves the outer labels at $s$ and $t$.
    If $f_o$ is the outer face, these labels are also preserved since $z_1,z_2\notin\{s,t\}$ and $z_3$ keeps its old outer label.
    Furthermore, each inner face has no large angle and is, thus, bounded by two directed paths, and only $s$ and $t$ may have small outer angles.
    Each triangular face of $G$ is either $f_\Delta$ or an inner face of a child $G_{x,y}$.
    Thus, every triangular face $f$ of $G$ is a face of $H$ with $f$ being an inner face of $H$ if and only if it is an inner face of $G$.

    Finally, let us address the treewidth of $H$.
    Let $B$ be a bag consisting of $s,t,v$ and all vertices that have a large outer angle in $H$.
    Only $s$ and $t$ may have small outer angles, so there are at most four large outer angles and consequently $|B|\leq 7$.
    For each augmented child $H_{x,y}$ consider a tree decomposition supplied by induction with a bag $B_{x,y}$ that contains~$x,y$ and all vertices that have a large outer angle in $H_{x,y}$.
    If necessary, attach a leaf bag containing precisely these vertices and use it as $B_{x,y}$. 
    By the same count as before, we have $|B_{x,y}| \leq 6$.
    If we added the edge $z_3z_1$, add $z_3$ to the bag $B_{x,y}$ of the child $H_{x,y}$ that contains~$z_1$. 
    As~$z_1$ has a large outer angle in this child, the bag now contains both ends of the new edge.
    Furthermore, since $B_{x,y}$ contained at most $6$ vertices before, it now has size at most~$7$.
    Finally, attach the three nodes corresponding to the bags $B_{s,v},B_{t,v},$ and $B_{s,t}$ to a new node corresponding to~$B$.
    This is depicted in \cref{fig:tree_decomposition_2tree}.
    The child decompositions cover all edges of the augmented children, and the enlarged bag covers the new edge if one was added.
    Every vertex of $B$ is in the designated bag of each child containing it, since it is a root of that child or has a large outer angle there.
    If an edge was added, $z_3$ also lies in $B$. Indeed, if $z_3\notin\Delta$, then $f_o$ had large angles at both $z_1$ and $z_3$, so it was outer and $z_3$ keeps its large outer angle.
    Thus, for each vertex~$v \in V(H)$, the bags containing $v$ form a connected subtree.
    All together, this gives us the desired tree decomposition.
    \begin{figure}
        \centering
        \includegraphics{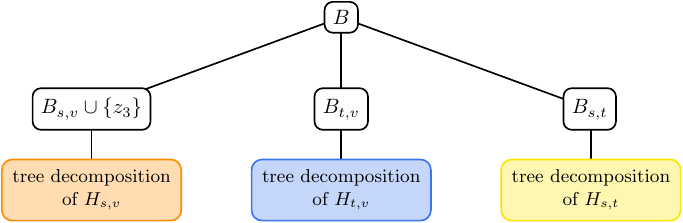}
        \caption{The tree decomposition of $H$ if $z_1 \in B_{s,v}$.
        Otherwise, $z_3$ is added to a different bag.}
        \label{fig:tree_decomposition_2tree}
    \end{figure}
\end{proof}

\section{Omitted details from~\texorpdfstring{\cref{sec:planar}}{Section 6}}

To reduce \textsc{Planar Treewidth} to \textsc{Upward Planar Triangulation}, we build each $2$-connected block $B$ of the input graph from a cycle by adding ears. 
Let $F$ be a subgraph of $B$.
An \defn{ear of $F$ in $B$} is a path in $B$ whose endpoints are distinct vertices of $F$ and whose internal vertices lie outside $F$. 
If the path consists of a single edge, that edge must belong to $E(B)\setminus E(F)$.
At each step, $F$ is the part of $B$ built so far, and we choose the ear within $B$.
The following lemma shows that adding an ear has the same effect on treewidth as adding an edge between its endpoints.

\begin{lemma}\label{lem:earTreewidth}
	Let $F$ be a $2$-connected undirected graph on at least three vertices, and let $\eta$ be an ear of $F$ with endpoints $u$ and $v$.
	Then $\operatorname{tw}(F\cup\eta)=\operatorname{tw}(F+uv)$.
	In particular, adding~$\eta$ increases the treewidth of $F$ by at most one.
\end{lemma}

\begin{proof}
    We write $\eta=x_0x_1\cdots x_r$, where $x_0=u$ and $x_r=v$.
	By contracting all edges of $\eta$ except $x_{r-1}v$, we get $F+uv$ as a minor of $F\cup\eta$. 
    Hence $\operatorname{tw}(F+uv)\leq \operatorname{tw}(F\cup\eta)$.
	
	For the reverse inequality, let $k=\operatorname{tw}(F+uv)$ and choose a $k$-tree containing $F+uv$. 
	Since $F$ contains a cycle, we have $k\geq 2$. 
	By the definition of a $k$-tree, every edge lies in a~$(k+1)$-clique and hence in a $k$-clique.
	Starting with the edge $x_0v=uv$, we add the internal vertices of $\eta$ in order. 
	For~$i=1,\dots,r-1$, we add $x_i$ by joining it to all vertices of a $k$-clique containing $x_{i-1}$ and $v$.
	This adds the ear edge $x_{i-1}x_i$ and the edge $x_iv$.
	If $i<r-1$, then~$x_iv$ lies in a $k$-clique to which we can attach $x_{i+1}$. 
	At the last step, $x_{r-1}v$ is itself the final edge of the ear.
	The resulting $k$-tree contains $F\cup\eta$, so $\operatorname{tw}(F\cup\eta)\leq k$.
	
	Moreover, adding $uv$ increases the treewidth of $F$ by at most one.
\end{proof}

Consider a step in the construction of the block $B$ in which we add an ear $\eta$ with endpoints $u$ and $v$ to the current subgraph $F$.
Before adding $\eta$, we orient $F$ to obtain an upward planar digraph with unique source~$u$ and unique sink~$v$.
If $F$ has treewidth at least three, then~\cref{thm:uniqueSourceUniqueSink,lem:earTreewidth} show that this digraph admits a triangulation preserving its treewidth if and only if adding $\eta$ leaves the treewidth of $F$ unchanged.

We can now prove the following:
\thmComplexityEquivalence*

\begin{proof}
	We first show how to use \textsc{Planar Treewidth} to decide whether an upward planar graph $G$ with unique source~$s$ and unique sink~$t$ admits a triangulation preserving its treewidth.
	Let $H$ be the underlying graph of~$G$.
	If $G$ has at most three vertices, then $G$ admits a triangulation preserving its treewidth if and only if $H$ is a triangle.
	We may therefore assume that $G$ has at least four vertices.
	If $k=\operatorname{tw}(H)$ is not given, we determine it by a binary search using \textsc{Planar Treewidth} on $H$. 
	By~\cref{thm:uniqueSourceUniqueSink}, $G$ admits a triangulation preserving its treewidth if and only if $k\geq 3$ and $\operatorname{tw}(H+st)\leq k$. 
	Since~$H+st$ is planar, we can test the latter condition by applying \textsc{Planar Treewidth} to $(H+st,k)$.

    \medskip
	Conversely, we now show how to use \textsc{Upward Planar Triangulation} on graphs with a unique source and a unique sink to decide \textsc{Planar Treewidth}. 
	Given a planar graph~$X$ and an integer~$\ell$, we compute $\operatorname{tw}(X)$ and compare it with $\ell$.
	We can do this one block at a time, since taking the disjoint union of two graphs or joining them at a single vertex gives a graph whose treewidth is the larger of the two treewidths. 
	Thus the treewidth of $X$ is the maximum treewidth of its blocks.
	
	We fix a $2$-connected block $B$ on at least three vertices and start with a cycle $F$ in $B$, so~$\operatorname{tw}(F)=2$. 
	While $F$ does not span $B$, choose a component $C$ of $B-V(F)$. 
	It has distinct neighbors $u$ and $v$ in $F$, since a sole neighbor would be a cut vertex of $B$. 
	As $C$ is connected, we can add to $F$ an ear $\eta$ joining $u$ and $v$ with all internal vertices in $C$. 
	Once $F$ spans $B$, we add the remaining edges as single-edge ears. 
	Every intermediate graph is $2$-connected, since adding an ear preserves $2$-connectivity.
	
	Now, consider an ear $\eta$ with endpoints $u$ and $v$, and let $F$ be the graph just before $\eta$ is added. 
	Because $F$ is $2$-connected, $F+uv$ is $2$-connected as well. 
	Moreover, $F+uv$ is planar because it is a minor of the planar graph $F\cup\eta$.
	By using the algorithm of Even and Tarjan~\cite{DBLP:journals/tcs/EvenT76}, we get a $uv$-numbering of $F+uv$ in linear time. 
	In this ordering, $u$ is first, $v$ is last, and every other vertex has both an earlier and a later neighbor. 
	Orienting each edge toward its later endpoint yields an acyclic digraph with unique source~$u$ and unique sink~$v$.
	We choose a face incident to $uv$ as the outer face, so both $u$ and $v$ lie on its boundary. 
	By~Di~Battista and Tamassia~\cite{DBLP:journals/tcs/BattistaT88}, this orientation of $F+uv$ admits an upward planar drawing.

    Let $D$ be the orientation induced on $F$. 
	Restricting the drawing to $F$ gives an upward planar drawing of $D$.
	The only edge that may be removed is $(u,v)$, so every vertex other than $u$ and $v$ retains an incoming and an outgoing edge.
	Since $u$ and $v$ each have a neighbor in $F$, they remain the unique source and the unique sink of $D$, respectively.
	
	The initial cycle has treewidth two. 
	Suppose that we have already determined $w=\operatorname{tw}(F)$. 
	We now show how to decide whether adding the next ear $\eta$ raises the treewidth from $w$ to~$w+1$.
	By~\cref{lem:earTreewidth}, $w\leq \operatorname{tw}(F\cup\eta) = \operatorname{tw}(F+uv)\leq w+1$.
	If $w=2$, we test directly whether~$F+uv$ has treewidth at most two using Bodlaender's algorithm for fixed treewidth~\cite{DBLP:journals/siamcomp/Bodlaender96}; in particular, the new treewidth is two if the test succeeds and three otherwise.
    If $w\geq 3$, then $F$ has at least four vertices and $\operatorname{tw}(F+uv)\geq 3$. 
	By~\cref{thm:uniqueSourceUniqueSink}, the minimum treewidth among all triangulations of $D$ is therefore $\operatorname{tw}(F+uv)$. 
	We apply \textsc{Upward Planar Triangulation} to $D$, supplying its known treewidth~$w$ if required.
	A~positive answer means that $F\cup\eta$ has treewidth $w$, and a negative answer
	means that it has treewidth~$w+1$.
	
	Repeating this step determines $\operatorname{tw}(B)$ for each block $B$ of $X$. 
	Each ear introduces a new edge of $X$, so there are at most $|E(X)|$ ears in total. 
	We apply \textsc{Upward Planar Triangulation} at most once per ear, and all other steps take polynomial time.
	Taking the maximum over the blocks gives $\operatorname{tw}(X)$, which we compare with $\ell$ to decide the given instance of \textsc{Planar Treewidth}.
\end{proof}

To show that the bound in~\cref{cor:uptw-plusone} is tight for every $k\geq 2$, we build a grid by adding one ear at a time and stop just before the treewidth first exceeds~$k$.

\begin{corollary}\label{cor:tightnessForSTGraphs}
	For every integer $k\geq 2$, there exists an upward planar graph of treewidth~$k$ with a unique source and a unique sink for which the minimum treewidth among all triangulations is $k+1$.
\end{corollary}

\begin{proof}
    Fix $k\geq 2$. 
	We build a $(k+1)\times(k+1)$ grid by adding the boundaries of its squares row by row, from left to right. 
	The first square gives a $4$-cycle. 
	Each subsequent square shares one side or two consecutive sides with the graph built so far, so its remaining sides form an ear. 
	Thus every intermediate graph is $2$-connected.
	
	The initial cycle has treewidth two, and the full grid has treewidth $k+1$. 
	Let $\eta$ be the first ear whose addition raises the treewidth above $k$, and let $F$ be the graph just before~$\eta$ is added.
	Since an ear increases the treewidth by at most one, $F$ has treewidth $k$ and~$F\cup\eta$ has treewidth $k+1$. 
	For the endpoints $u$ and $v$ of $\eta$, \cref{lem:earTreewidth} therefore gives $\operatorname{tw}(F+uv)=\operatorname{tw}(F\cup\eta)=k+1$.

    In the drawing inherited from the grid, $\eta$ runs from $u$ to $v$ without meeting $F$ in between. Hence $u$ and $v$ lie on the boundary of a common face of the drawing of $F$.
	As in the proof of~\cref{thm:complexityEquivalence}, we can therefore orient $F$ to obtain an upward planar graph $G$ with unique source~$u$ and unique sink~$v$. 
	Then $G$ has treewidth $k$ and contains the four vertices of the initial cycle.
	By~\cref{thm:uniqueSourceUniqueSink}, the minimum treewidth among all triangulations of~$G$ is $\max\{3,\operatorname{tw}(F+uv)\}=k+1$.	
\end{proof}

\section{Omitted details from~\texorpdfstring{\cref{sec:triangulation-hardness}}{Section 7}}

We now give the details of our complexity result.
We show a reduction from \textsc{Circulating Orientation} to show that deciding whether a given graph admits an upward planar triangulation of treewidth at most $k$ is \NP-complete.
We begin with an auxiliary lemma.

\begin{lemma}\label{lem:internally-vertex-disjoint-paths}
    Let $X$ be a connected plane graph of treewidth at most $k$ whose outer face is bounded by a simple cycle and whose bounded faces are triangles.
    If distinct vertices $v_i$ and~$v_j$ are connected by $k+1$ internally vertex-disjoint paths, then $X$ contains a $v_iv_j$-path of at most $k$ edges.
\end{lemma}

\begin{proof}
    Since every bounded face of $X$ is a triangle, we get a tree decomposition for $X$ with width at most $k$ from a bound shown by Hamann and Wei\ss auer~\cite{DBLP:journals/siamdm/HamannW16} in which the vertices from every bag induce a connected subgraph. 
    We now root the decomposition at a bag containing $v_i$, and consider a bag $B$ containing $v_j$ and that is closest to the root bag. 
    If~$v_i\not\in B$, the intersection of $B$ with its parent separates $v_i$ from $v_j$.
    The parent omits $v_j$, so the separator has size at most $\vert B\vert -1 \leq k$; hence, it contains too few vertices to meet all $k+1$ internally disjoint paths.
    Thus, $B$ contains both $v_i$ and $v_j$.
    Because this bag contains at most $k+1$ vertices, it must contain a $v_iv_j$ path of length at most $k$.
\end{proof}

For the following proof, we make use of a class of upward planar graphs called \defn{tendrils}~\cite{DBLP:journals/siamcomp/GargT01}.
For a formal definition, we refer to the original paper by Garg and Tamassia~\cite{DBLP:journals/siamcomp/GargT01}, and for a depiction of the tendril $T_1$, see \cref{fig:T1}.
We need the following properties of tendrils which either follow immediately from their definition or are shown in~\cite{DBLP:journals/siamcomp/GargT01}.
Let $q\geq 1$.
\begin{itemize} 
    \item Each tendril $T_q$ has $10q \in \mathcal{O}(q)$ vertices.
    \item Each tendril $T_q$ has a unique upward planar embedding that is bounded by two paths between its \defn{poles} $s$ and $t$.
    One of these paths contributes $2q$ large angles and no small angles, while the other contributes $2q$ small angles and no large angles.
    \item The underlying undirected graph of each tendril $T_q$ is biconnected.
\end{itemize}

\thmNPCompleteness*

\begin{proof}
    We reduce from \textsc{Circulating Orientation}~\cite{DBLP:journals/jcss/DidimoLP19} which asks whether the edges of a planar graph $P$ with nonnegative integer weights can be oriented so that the total incoming weight equals the total outgoing weight at every vertex of~$P$.
    This problem remains \NP-hard even when $P$ is a simple $3$-connected
    plane triangulation and the weights are given in unary, as shown by Jansen, Khazaliya, Kindermann, Liotta, Montecchiani, and Simonov~\cite{DBLP:journals/siamdm/JansenKKLMS26}.

    We will encode the weight imbalance at each vertex of $P$ by angle contributions around its dual face, so that the constructed digraph admits an upward planar triangulation of treewidth at most~$k$ if and only if $P$ has a circulating orientation.

    \medskip
    \descriptionlabel{Construction.}
    Let $D$ be the $3$-connected plane dual of~$P$. 
    The dual edge of each edge~$e=xy$ separates the faces $F_x$ and $F_y$ corresponding to the vertices $x$ and~$y$. 
    We choose an outer edge $st$ of~$D$, and give $D$ an upward plane orientation with unique source $s$ and unique sink~$t$, as in the proof of~\cref{thm:complexityEquivalence}.
    Let $m$ denote the number of edges of $P$. 
    We~use $k$ as the target treewidth and $M$ as a common scaling factor for the edge weights. 
    We fix both later.
    From the oriented dual $D$, we construct a digraph $G_0$ and an auxiliary digraph~$H$. 
    In both digraphs, we keep the dual arc of every zero-weight edge.
    For each positive-weight edge $e$ with dual arc $u\to v$ and weight $w(e)$, let $q=M\cdot w(e)$.
    We delete $u\to v$ and insert a copy of the tendril~$T_q$ with source pole $u$ and new sink pole $a_e$.

    In $H$, we add the arc $a_e\to v$. 
    In $G_0$, we join $a_e$ to $v$ by $k+1$ internally vertex-disjoint paths, each with $2q$ new internal vertices.
    Along each path, the arcs alternate in their direction, with the first arc leaving $a_e$ and the last arc entering~$v$, see~\cref{fig:tendrils,fig:hardness-graphs}.

    Finally, we choose an arc $p\to r$ of $G_0$ and identify it with a boundary edge of a $k\times k$ grid~$Q$. 
    We orient $Q$ in the same way as $D$, with unique source $p$ and unique sink~$r$, and denote the resulting digraph by~$G$.
    Since $T_q$ has $\mathcal{O}(q)$ vertices and the weights are given in unary, the construction takes polynomial time.

    \begin{figure}[htb]
\captionsetup[subfigure]{justification=centering}%
    \centering
    \begin{subfigure}{0.25\textwidth}%
        \centering
        \includegraphics[page=1]{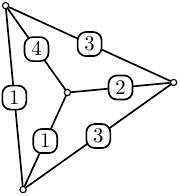}
        \subcaption{}
    \end{subfigure}%
    \begin{subfigure}{0.352\textwidth}%
        \centering
        \includegraphics[page=2]{figures/hardness-graphs.pdf}
        \subcaption{}
    \end{subfigure}%
    \begin{subfigure}{0.352\textwidth}%
        \centering
        \includegraphics[page=3]{figures/hardness-graphs.pdf}
        \subcaption{}
    \end{subfigure}%
    \caption{(a) The weighted dual $D$ and the corresponding graphs
(b) $G_0$ and (c) $H$. For an edge of weight $i$, the blue region
labeled $T_i$ represents the tendril $T_{Mi}$. The orange region
labeled $P_i$ represents $k+1$ internally vertex-disjoint paths,
each with $2Mi$ internal vertices. In $H$, a single arc $a_e\to v$
replaces each such set of paths.}
    \label{fig:hardness-graphs}
\end{figure}

    \medskip
    \descriptionlabel{Upward planarity.}
    In the embedding of $D$, we draw each tendril along its dual arc~$u\to v$ and its $a_ev$ paths side by side. 
    This preserves bimodality at $u$ and $v$, and at $a_e$ the incoming tendril edges and outgoing path edges each occur consecutively. 
    The underlying graph of $G_0$ is $2$-connected since it is obtained from a subdivision of $D$ by replacing edges with~$2$-connected graphs joining their endpoints.

    We keep the large angles of $D$ in their original faces and retain the labels at all nonpole tendril vertices. 
    In every upward planar drawing of $T_q$ alone, one of the two outer boundary paths between its poles has $2q$ more small than large outer angles at its internal vertices, and the other has $2q$ more large than small~\cite{DBLP:journals/siamcomp/GargT01,DBLP:journals/siamdm/JansenKKLMS26}.
    Traverse each alternating path from $a_e$ to~$v$. 
    If the tendril contributes more small than large angles to the face on the left of the original arc $u\to v$, place the large angle at every internal vertex of the path on its left. 
    Otherwise, place all these large angles on its right. 
    The remaining labels follow from (UP0)--(UP2).

    On each original face, the outermost path cancels the tendril's contribution, and the angle at $a_e$ is flat. Between consecutive paths, the contributions also cancel, leaving two small angles, one at~$a_e$ and one at~$v$.
    The inner tendril faces retain their labels since the large pole angles were on the exterior. 
    Thus (UP3) holds on every face of~$G_0$.

    Finally, we insert $Q$ along $pr$ in an incident face of~$G_0$. 
    Since $p$ and $r$ are the unique source and sink of $Q$, (UP3) forces their outer angles to be large and all other outer angles of $Q$ to be flat.
    Keeping the old labels of the incident face at $p$ and $r$ therefore preserves~(UP0)--(UP3). 
    The union is still $2$-connected and its embedding is bimodal, so~\cref{thm:angles} gives an upward planar drawing of~$G$.

    \medskip
    \descriptionlabel{From a circulation to a triangulation.}
    Fix a circulating orientation of~$P$. 
    For each positive-weight edge $e$ directed from $x$ to $y$, reflect its tendril if necessary so that it contributes~$-2Mw(e)$ to $F_x$ and $+2Mw(e)$ to~$F_y$. 
    Here the contribution counts large minus small angles at the internal vertices of the corresponding boundary path. The total contribution on $F_x$ is therefore $2M$ times the difference between the incoming and outgoing weights at $x$, which is zero. 
    In $H$, the angles on either side of the arc $a_e\to v$ at $a_e$ are flat. 
    Thus every face inherited from $D$ satisfies~(UP3). 
    The~inner tendril faces, vertex labels, bimodality, and $2$-connectivity are as above, so~\cref{thm:angles} gives an upward embedding of~$H$.

    We now enclose an upward straight-line drawing of~$H$ in a triangle, and choose all vertex heights distinct. 
    We triangulate its interior while retaining the edges of $H$, and orient the added edges upwards. \cref{le:no_vertices_needed} now gives a spanning upward triangulation $S$ of~$H$. 
    We now fix $n=m+\sum_e w(e)+c$, $k=n^3$, and $M=n^4$. 
    Since each tendril $T_q$ has $\mathcal{O}(q)$ vertices, $|V(S)|=|V(H)|=\mathcal{O}(n^5)$. 
    Hence $\tw(S)=\mathcal{O}(n^{5/2})\le k$ for a sufficiently large constant~$c$, as shown by Bodlaender~\cite{DBLP:journals/tcs/Bodlaender98}.

    Now, in an upward straight-line drawing of $S$, we keep each arc $a_e\to v$ and insert the corresponding alternating paths one at a time. 
    For a path $a_e,z_1,\ldots,z_{2q},v$, we place $z_1$ inside a bounded triangular face incident to $a_ev$, and join it to all three corners. 
    For $i>1$, we perform the same operation with $z_i$ in the new triangle with corners $a_e, v$, and $z_{i-1}$. 
    Each such triangle contains interior points at every height strictly between $a_e$ and $v$.
    We can therefore place the vertices with odd index above the ones labeled with an even index, so directing the new edges upwards realizes every prescribed arc.
    At each insertion, the three corners occur together in a bag because they form a clique. 
    We attach to it a new bag containing the corners and the newly inserted vertex. 
    Since $k\ge3$, the resulting spanning upward triangulation $S_0$ of $G_0$ still has treewidth at most~$k$.

    Finally, we attach $Q$ to $S_0$ along $p\to r$ as in the upward-planarity argument. 
    The union retains the adjacent unique source and sink of $S_0$: the grid adds only outgoing arcs at $p$ and incoming arcs at $r$, and every other grid vertex has both. 
    Since the two graphs share only the edge $pr$ and its endpoints, we can join their optimal tree decompositions at bags containing $p$ and $r$. 
    Thus $\tw(S_0\cup Q)=\max\{\tw(S_0),\tw(Q)\}=k$. 
    By~\cref{thm:uniqueSourceUniqueSink}, the union has a spanning upward triangulation of treewidth~$k$. 
    This also triangulates $G$, since $G_0$ and~$S_0$ live on the same vertex set.
    
    \medskip
    \descriptionlabel{From a triangulation to a circulation.}
    Fix an upward drawing of a triangulation $T$ of $G$ with $\tw(T)\le k$.
For each positive-weight edge $e$, let $B_e$ be the union of its $k+1$
alternating $a_ev$ paths. The graph $G_0\setminus V(B_e)$ is connected since
$D-v$ is connected and the surviving vertices introduced on each edge
incident with $v$ remain connected to its other endpoint. 
Consider the drawing of $B_e$ alone. The connected graph $G_0\setminus V(B_e)$
lies in a single face $f$ of this drawing, since it is disjoint from
$B_e$. Every edge of $G_0$ joining this graph to $a_e$ or $v$ also lies
in $f$ except at that endpoint. The boundary of $f$ consists of two
$a_ev$ paths of~$B_e$.
On the sphere, the other side of this boundary cycle contains all $k+1$
paths and is filled by triangles of $T$. The subgraph there, including
the cycle, has treewidth at most~$k$. \Cref{lem:internally-vertex-disjoint-paths} therefore gives an
undirected $a_ev$ path of at most $k$ edges in this region. The
regions for distinct edges meet only at shared endpoints, since each
consists of the closed faces between consecutive paths of its own set.

For each tendril $T_q$, consider its drawing inherited from $T$ and
retain only the boundary path contributing $+2q$ to the outer face of the tendril. 
Its angles on that side are unchanged. 
Each internal vertex now has degree two, so its two angles are either both flat
or one large and one small. 
Hence the opposite side contributes $-2q$. 
Together with the short paths and the zero-weight
arcs, the retained paths form a subdivision of $D$ in the upward drawing.
For each vertex $x$ of $P$, recall that $F_x$ is the face of the
dual graph $D$ corresponding to~$x$. Since $D$ is $3$-connected,
its embedding on the sphere is unique up to reflection. Thus the
subdivided boundary of $F_x$ bounds a face in the retained drawing,
which we also denote by~$F_x$.

Orient each positive-weight edge toward the endpoint whose face receives the positive contribution, and orient zero-weight edges arbitrarily.
If $\delta(x)$ is the incoming minus outgoing weight at $x$, the tendril paths on $F_x$ contribute $2M\delta(x)$. 
Each edge incident with~$x$ accounts for at most $k+1$ other angles, counting one original vertex, at most one junction, and at most $k-1$ internal vertices of a short path. 
By (UP3), the face total is $\pm2$. 
Hence~\mbox{$|2M\delta(x)|\le 2+m(k+1)<2M$}, so integrality forces $\delta(x)=0$ at every vertex.

    \medskip
    \descriptionlabel{Prescribing the input treewidth.}
    For every instance, the underlying graph of $H$ is planar and $2$-connected. 
Since $|V(H)|=\mathcal{O}(n^5)$, the planar treewidth bound gives $\tw(H)=\mathcal{O}(n^{5/2})\le k$. 
Starting from $H$, add the alternating paths one at a time while retaining each auxiliary edge $a_ev$. 
Each path is an ear whose endpoints are already adjacent, so adding it preserves $2$-connectivity and, by~\cref{lem:earTreewidth}, the treewidth. Deleting the auxiliary edges now gives $G_0$, hence $\tw(G_0)\le k$.

Since $G_0$ and $Q$ also meet exactly in the edge $pr$ and its endpoints, the same argument gives $\tw(G)=\max\{\tw(G_0),\tw(Q)\}=k$. 
Every triangulation contains $G$, so on these instances a triangulation has treewidth at most~$k$ if
and only if it preserves the input treewidth.

Finally, an \NP{} certificate for the threshold problem consists of the added arcs on $V(G)$, a plane embedding of the augmented graph with a specified outer face, an angle labeling, and a tree decomposition of width at most~$k$ with at most $|V(G)|$ bags. 
We can check in polynomial time that the digraph is acyclic, the embedding is bimodal, every face is triangular, the labels satisfy (UP0)--(UP3), and the decomposition is valid and has the claimed width.

\medskip
Thus the threshold problem is \NP-complete, and our reduction proves
\NP-hardness even for $2$-connected inputs whose treewidth equals
the given bound~$k$.
\end{proof}

\end{document}